\documentclass[a4paper,11pt]{article}
\usepackage[utf8]{inputenc}
\usepackage[dvipsnames]{xcolor}
\usepackage[numbers,sort&compress]{natbib}
\usepackage{jheppub}

\newcommand{\vk}{\varkappa}
\newcommand{\Fone}{{}_1F_1}
\newcommand{\eps}{\epsilon}
\newcommand{\tpsi}{\widetilde{\psi}}
\definecolor{corrcolor}{rgb}{0,0,0}
\newcommand{\corr}[1]{{\color{corrcolor}#1}}

\makeatletter\gdef\@fpheader{}\makeatother
\title{Landau levels with a twist: Dirac fermions in a rotating helical background}

\author[a]{Antonino Flachi}
\author[b]{and Vincenzo Vitagliano}
\affiliation[a]{Department of Physics \& Research and Education Center for Natural Sciences,\\
Keio University, 4-1-1 Hiyoshi, Yokohama, Kanagawa 223-8521, Japan}
\affiliation[b]{DIME, Universit\`a di Genova, Via all'Opera Pia 15, 16145 Genova, Italy \& INFN Sezione di Genova, Via Dodecaneso 33, 16146 Genova, Italy}
\emailAdd{flachi@phys-h.keio.ac.jp}
\emailAdd{vincenzo.vitagliano@unige.it}

\abstract{The spectrum of a quantum field preserves information about the global structure of the background even when the latter is locally flat. This dependence affects Landau degeneracy when the system is immersed in a uniform magnetic field. In this work, we study such effects for a spin-1/2 field in an axially symmetric (possibly rotating) background with an ideal screw dislocation. We construct the fermionic modes, recovering the standard relativistic modes of the unbounded Landau problem in the appropriate limits. The screw-dislocation parameter enters the mode equations through a coupling between the longitudinal momentum and the angular sector. In the unbounded problem, the longitudinal momentum, which interpolates between consecutive Landau levels as the momentum changes, shifts the levels that are formed by states near the defect. For a system confined within a cylindrical region, we formulate the problem in terms of spectral boundary conditions at finite radius and express the allowed energies in terms of the real zeros of Kummer functions, together with exact zero modes localised at the wall, whose existence depends on the boundary prescriptions, as we show by replacing the prescription at the axis with a hollow core of finite radius. \corr{Comparing with MIT bag conditions, we also find that the number of orbitals that each Landau level keeps in the cylinder is not simply fixed by the magnetic flux, but depends on the condition at the wall and, for the bag, on the fermion mass.} In the presence of a defect, we find an asymmetric longitudinal dispersion relation even when rotation is set to zero, while imposing periodicity along the axis with the same period of the dislocation makes the defect transparent to the system spectrum, up to a quasi-periodic phase that plays the role of an Aharonov--Bohm flux.}

\begin{document}
\maketitle
\flushbottom

\section{Introduction}
\label{sec:intro}

Quantum fields probe more than the local curvature of the background in which they propagate: even in the case of a locally flat geometry, both global properties and boundary conditions constrain the admissible quantum states. How the global structure leaves observable signatures on quantum phenomena is already illustrated in the quantum-mechanical setup of the Aharonov--Bohm effect \cite{Aharonov:1959,Ehrenberg:1949}: the magnetic flux trapped in an inaccessible region induces a relative phase shift in the wave functions of charged particles passing around it, irrespective of the fact that the magnetic field vanishes along the paths. In quantum field theory, the global properties similarly influence the structure of the quantum vacuum: a different identification of spacetime points (for example, by imposing different periodicities or quotient constructions) \cite{DeWitt:1979,Helliwell:1986,Linet:1987}, or the introduction of boundary surfaces \cite{Casimir:1948,Bordag:2009}, alters the mode spectrum and can generate vacuum stresses \cite{Hiscock:1987}. In the context of interacting fields, these modifications can further catalyse symmetry breaking (respectively, restoration) and the possible formation of condensates (respectively, their suppression) \cite{Flachi:2012,Flachi:2013}.

Linear defects provide a natural arena to explore the interplay between geometrical and topological aspects and quantum properties. When a suitable homogenisation procedure is carried out on defective media, cutting, folding and regluing of the material become encoded in the geometrical structure of its continuum description \cite{Volterra:1907,Bilby:1955,Kleinert:1989,Katanaev:1992,Katanaev:2005}. For interacting fields on deformed ``kirigami'' lattices, the curvature and boundary conditions resulting from the homogenisation can even compete in the formation of a corresponding condensate \cite{Castro:2018,Flachi:2019}. For one of the simplest settings, an ideal screw dislocation, the metric is locally flat away from the dislocation axis, but moving around the defect is associated with a translation parallel to the axis \cite{Galtsov:1993,Puntigam:1997}: the coordinates in which the metric assumes a locally Minkowskian form fail to return to their initial values after a complete circuit and instead exhibit a shift in the longitudinal direction. For field modes with definite longitudinal momentum, the translation induces an extra phase factor \cite{Kawamura:1978,Bausch:1998,deSousaGerbert:1989cmp}, unveiling the link between propagation along the defect and the angular dependence of the state. Therefore, despite the geometry being locally flat, its global structure can still be reflected in the spectral properties of the field.

This becomes particularly relevant in the presence of a magnetic field aligned with the defect. In the ordinary Landau problem (charged particles in a homogeneous and unbounded background), the energy of a charged particle is quantised in the transverse plane \cite{Landau:1930}, while the propagation along the background field remains continuous; each Landau level contains degenerate states, distinguished by an angular quantum number. When a screw dislocation is introduced along the magnetic field, the longitudinal momentum enters the radial equation together with the angular quantum number, and can therefore also affect the transverse energy levels, raising the question of how the familiar energy levels of the Landau spectrum and their degeneracies are modified \cite{Furtado:1999,Marques:2001,Carvalho:2011,Cunha:2016,ZareEtAl2022, FurtadoEtAl2026}. The interest in these modifications, of course, extends beyond the one-particle problem: for interacting theories, where the low-energy density of states plays an essential role in magnetic catalysis \cite{Gusynin:1994,Gusynin:1996,Miransky:2015}, magnetic and geometric effects can combine nontrivially in the phenomenon of fermion condensation \cite{Flachi:2015}; in this regard, a locally flat helical background then provides a complementary setting to investigate the interplay between geometric information and magnetic field through global identification of points rather than smooth local curvature.

The angular dependence introduced as a consequence of the global geometric structure becomes directly relevant when the system starts rotating; being coupled to the total angular momentum, rotation introduces an energy shift which distinguishes states that would otherwise belong to the same degenerate Landau level; states with different angular quantum numbers acquire different rotational energies. In the case of Dirac fermions in a magnetic background, this coupling indeed removes the angular degeneracies of the Landau levels \cite{Vilenkin:1980}, raising an analogy between rotation and chemical potential \cite{Chen:2016,Fukushima:2019}; for the Nambu--Jona-Lasinio model, the combined effect of rotation and magnetic field could induce a suppression of the chiral condensate \cite{Jiang:2016,Chernodub:2017jhep}, a phenomenon known as rotational magnetic inhibition \cite{Chen:2016,Hattori:2016}. The geometry we consider in this paper extends the analysis of the spectrum to a situation in which longitudinal and angular motions are already intimately connected by the helical structure of the spacetime: understanding how this link affects the Dirac equation in a rotating frame appears to be the first step toward finding the response of magnetised fermions to global information.

There is still another requirement to proceed with the formulation of the spectral problem under these assumptions, and that is the identification of the viable spatial region within which rotation takes place: in order to guarantee that co-rotating observers remain timelike, the system must be confined in a cylinder with a radial size compatible with the causality constraint \cite{Duffy:2003,Ambrus:2014}. The condition imposed at the cylindrical wall, then, contributes to determine the final spectrum, together with the behaviour of the field at the defect axis. Studies of fermions confined in rotating cylinders have explicitly shown how different prescriptions for the boundary conditions lead to different quantum observables \cite{Ambrus:2016,Ebihara:2017,Chernodub:2017prd}. In the present work, we study a Dirac field in a rotating helical background with a magnetic field (aligned with the defect axis) and spectral boundary conditions\corr{, and compare them with MIT bag conditions}. Building on the previous analyses of rotating magnetised fermions \cite{Chen:2016,Liu:2018,Chen:2017}, we investigate how the presence of the screw dislocation modifies Landau quantisation. We consider both the unbounded Landau problem, which provides a useful sanity check on the mode equations and their limiting cases, and the quantisation in a finite-size cylindrical domain; our aim is to clarify how the helicoidal structure affects the admissible fermionic states and their energies, paving the way for the future analysis of the vacuum and thermodynamic properties of the system.

\section{Background geometry and field equations}
\label{sec:geometry}

We consider a fermionic field theory on an axially symmetric rotating background containing an \emph{isolated} screw dislocation; the rotation and the defect axes are both aligned with the $z$ direction, with the angular velocity $\Omega$ taken to be constant. The parameter $\vk$, measuring the strength of the dislocation, has the dimension of a length, with the magnitude of the corresponding Burgers vector being $2\pi|\vk|$ \cite{Kleinert:1989}\footnote{For comparison, a uniform distribution of parallel screw dislocations with Burgers vector component $\beta_z$ and areal density $A$ can be described by a longitudinal coframe $\theta^3=dz-(\beta_z A/2)r^2d\varphi$. The coefficient $\beta_z A/2$ then has the dimension of inverse length. This construction describes a different geometry from the isolated defect considered here.}. In Cartesian coordinates $x^\mu=(t,x,y,z)$ with $r^2=x^2+y^2$, the metric is
\begin{equation}
g_{\mu\nu}=
\begin{pmatrix}
1-r^2\Omega^2 & y\Omega & -x\Omega & 0\\
y\Omega & -1-\frac{y^2\vk^2}{r^4} & \frac{xy\vk^2}{r^4} & -\frac{y\vk}{r^2}\\
-x\Omega & \frac{xy\vk^2}{r^4} & -1-\frac{x^2\vk^2}{r^4} & \frac{x\vk}{r^2}\\
0 & -\frac{y\vk}{r^2} & \frac{x\vk}{r^2} & -1
\end{pmatrix}.
\label{eq:metric}
\end{equation}
In cylindrical coordinates (defined by $x=r\cos\varphi$ and $y=r\sin\varphi$, leaving $t$ and $z$ unchanged) the corresponding line element takes the more transparent form
\begin{equation}
ds^2=g_{\mu\nu}dx^\mu dx^\nu=dt^2-r^2\left(d\varphi+\Omega dt\right)^2-dr^2-\left(dz-\vk d\varphi\right)^2.
\label{eq:line}
\end{equation}
For $\vk=0$ the metric describes a flat spacetime in a uniformly rotating frame, which reduces to the usual inertial form when the angular velocity $\Omega$ is further set to zero. The coupling between $z$ and $\varphi$ does not produce local curvature outside of the main axis: away from the defect axis, the metric is in fact locally Minkowskian, as can be seen by introducing
\begin{equation}
T=t,\qquad \Phi=\varphi+\Omega t,\qquad Z=z-\vk\varphi\,,
\label{eq:localcoord}
\end{equation}
and bringing locally the line element to $ds^2=dT^2-dr^2-r^2d\Phi^2-dZ^2$. At fixed $z$, a complete circuit around the axis changes $Z$ of a quantity equal to $-2\pi\vk$. This change in the longitudinal direction carries information about the dislocation, and hence about the geometry of the system, even with a vanishing local curvature. In what follows, we use the Levi--Civita torsionless connection on the exterior region $r>0$; the axis itself of the ideal defect is not explicitly included: an explicit description of the core would require a prescription for the torsion concentrated there (see for example \cite{Puntigam:1997,Tod:1994}; see also Sec.~\ref{sec:modes} for a more detailed discussion). The rotating observers we consider here remain at fixed $r$, $\varphi$ and $z$, meaning that, in the locally Minkowskian coordinates, the corresponding trajectories have fixed $r$ and $Z$, while $\Phi(T)=\varphi_0+\Omega T$. Tangents to these trajectories are timelike only when $1-\Omega^2r^2>0$, which translates into a causality restriction to the system, constrained to be confined within a cylindrical region of radius $R$.

In order to write the Dirac equation, we choose an orthonormal frame with $\eta_{ab}=\mathrm{diag}(1,-1,-1,-1)$ and $g^{\mu\nu}=e_a{}^{\mu}\eta^{ab}e_b{}^{\nu}$. A convenient inverse tetrad is (rows are labelled by the frame index $a$ and columns by the coordinate index $\mu$)
\begin{equation}
e^\mu_a=
\begin{pmatrix}
1 & y\Omega & -x\Omega & -\vk\Omega\\
0 & 1 & 0 & -\frac{y\vk}{x^2+y^2}\\
0 & 0 & 1 & \frac{x\vk}{x^2+y^2}\\
0 & 0 & 0 & 1
\end{pmatrix}\,.
\label{eq:tetrad}
\end{equation}

In the limit of vanishing $\vk$, the tetrad reproduces that of \cite{Chen:2016}. The corresponding dual coframe is
\begin{equation}
\theta^0=dt,\qquad \theta^1=dx-\Omega y\,dt,\qquad \theta^2=dy+\Omega x\,dt,\qquad \theta^3=dz-\vk\,d\varphi.
\label{eq:coframe}
\end{equation}

Introduced the constant Dirac matrices $\gamma^a$ satisfying the usual Clifford algebra relations $\{\gamma^a,\gamma^b\}=2\eta^{ab}$, and the coordinate matrices as $\gamma^\mu(x)=e_a{}^\mu\gamma^a$, the covariant Dirac equation in a general curved background reads \cite{Birrell:1982,Parker:2009}
\begin{equation}
\left[i\gamma^\mu\left(D_\mu+\Gamma_\mu\right)-m\right]\psi=0\,,
\label{eq:dirac}
\end{equation}
where $m$ is the fermion mass, the electromagnetic coupling is included in the gauge derivative, $D_\mu=\partial_\mu+ieA_\mu$, and the spinor-connection convention adopted is given by
\begin{align*}
\Gamma_\mu &= -\frac{i}{4}\omega_{\mu ij}\sigma^{ij}\\
\omega_{\mu ij} &= g_{\alpha\beta}e_i{}^\alpha\left(\partial_\mu e_j{}^\beta+\Gamma^\beta_{\mu\nu}e_j{}^\nu\right)\\
\sigma^{ij} &= \frac{i}{2}\left[\gamma^i,\,\gamma^j\right]\,;
\end{align*}
here, $i$ and $j$ are orthonormal frame indices, and $\Gamma^\beta_{\mu\nu}$ are the Christoffel symbols. Since $d\theta^3=0$ for $r>0$, in this frame there is no contribution to the spin connection from the screw dislocation: using Cartan's torsion-free equations, the only nonvanishing connection one-forms are $\omega_{12}=-\omega_{21}=\Omega\,dt$ which in turn gives
\begin{equation}
\Gamma_t=-\frac{i\Omega}{2}\sigma^{12},\qquad \Gamma_x=\Gamma_y=\Gamma_z=0\,.
\label{eq:spinconn}
\end{equation}

Substituting into the Dirac equation the tetrad, the spinor connection and the magnetic potential yields
\begin{align*}
0={}&\left[i\gamma^0\left(\partial_t+\Omega\left(y\partial_x-x\partial_y\right)-\vk\Omega\partial_z-\frac{i}{2}\Omega\sigma^{12}\right)\right.\\
&\left.+i\gamma^1\left(\partial_x+ieA_x-\frac{\vk y}{r^2}\partial_z\right)+i\gamma^2\left(\partial_y+ieA_y+\frac{\vk x}{r^2}\partial_z\right)+i\gamma^3\partial_z-m\right]\psi\,.
\end{align*}

In the limit of vanishing $\vk$, we recover the result of \cite{Chen:2016}, with the gauge potential in the inertial frame given by\footnote{In the rotating coordinate basis, the same potential has components $A_\mu=(-B\Omega r^2/2,By/2,-Bx/2,0)$, so that its temporal tetrad component vanishes, $A_\mu e_0{}^\mu=0$.} $A_a=(0,By/2,-Bx/2,0)$.

The expression in Cartesian coordinates so far fixes the frame and the gauge conventions, but cylindrical coordinates are more suitable to lately separate the mode equations; regrouping then radial and angular derivatives, the Dirac equation becomes
\begin{align*}
0={}&\bigg[i\gamma^0\left(\partial_t-\Omega\left(\partial_\varphi+\vk\partial_z+\frac{i}{2}\sigma^{12}\right)\right)\\
&\quad+i\gamma^1\left(\cos\varphi\,\partial_r-\frac{\sin\varphi}{r}\partial_\varphi+ieA_x-\frac{\vk\sin\varphi}{r}\partial_z\right)\\
&\quad+i\gamma^2\left(\sin\varphi\,\partial_r+\frac{\cos\varphi}{r}\partial_\varphi+ieA_y+\frac{\vk\cos\varphi}{r}\partial_z\right)+i\gamma^3\partial_z-m\bigg]\psi\\
={}&\bigg[i\gamma^{\hat t}\left(\partial_t-\Omega\left(\partial_\varphi+\vk\partial_z+\frac{i}{2}\sigma^{12}\right)\right)+i\gamma^{\hat r}\partial_r\\
&\quad+\frac{i}{r}\gamma^{\hat\varphi}\left(\partial_\varphi+\vk\partial_z-\frac{ieB}{2}r^2\right)+i\gamma^{\hat z}\partial_z-m\bigg]\psi,
\end{align*}
where we have introduced the rotated flat-frame matrices
\begin{align*}
\gamma^{\hat t}&=\gamma^0,\\
\gamma^{\hat r}&=\cos\varphi\,\gamma^1+\sin\varphi\,\gamma^2,\\
\gamma^{\hat\varphi}&=-\sin\varphi\,\gamma^1+\cos\varphi\,\gamma^2,\\
\gamma^{\hat z}&=\gamma^3.
\end{align*}
As a side comment on the notation, the hatted labels in the definition of the previous gamma matrices refer to local frame directions (they are not coordinate indices): the matrices so defined satisfy the flat-space Clifford algebra and should be distinguished from the coordinate matrices $\gamma^\mu(x)=e_a{}^\mu\gamma^a$ entering the covariant Dirac equation. The explicit dependence of these matrices from the angle $\varphi$ can be removed introducing a local spinor transformation,
\begin{align*}
0=S^{-1}&\bigg[i\gamma^{\hat t}\left(\partial_t-\Omega\left(\partial_\varphi+\vk\partial_z+\frac{i}{2}\sigma^{12}\right)\right)+i\gamma^{\hat r}\partial_r\\
&\quad+\frac{i}{r}\gamma^{\hat\varphi}\left(\partial_\varphi+\vk\partial_z-\frac{ieB}{2}r^2\right)+i\gamma^{\hat z}\partial_z-m\bigg]S(S^{-1}\psi),
\end{align*}
where we choose
\begin{equation}
S=e^{-\frac{i\varphi}{2}\sigma^{12}}=\cos\frac{\varphi}{2}-i\sigma^{12}\sin\frac{\varphi}{2}.
\label{eq:S}
\end{equation}

This transformation satisfies
\begin{align}
S^{-1}\gamma^{\hat t}S&=\gamma^0, & S^{-1}\gamma^{\hat r}S&=\gamma^1,\nonumber\\
S^{-1}\gamma^{\hat\varphi}S&=\gamma^2, & S^{-1}\gamma^{\hat z}S&=\gamma^3.
\label{eq:Sgamma}
\end{align}
Since $S$ depends on $\varphi$, this change also generates terms from the angular derivatives: making these contributions explicit, the Dirac equation can be finally rewritten as
\begin{align}
0={}&\bigg[i\gamma^0\left(\partial_t-\Omega\left(\partial_\varphi+\vk\partial_z+\frac{i}{2}\sigma^{12}\right)\right)-i\Omega S^{-1}\gamma^{\hat t}(\partial_\varphi S)+i\gamma^1\partial_r\nonumber\\
&\quad+\frac{i}{r}\gamma^2\left(\partial_\varphi+\vk\partial_z-\frac{ieB}{2}r^2\right)+\frac{i}{r}S^{-1}\gamma^{\hat\varphi}(\partial_\varphi S)+i\gamma^3\partial_z-m\bigg](S^{-1}\psi)=\nonumber\\
={}&\bigg[i\gamma^0\left(\partial_t-\Omega(\partial_\varphi+\vk\partial_z)\right)+i\gamma^1\partial_r+\frac{i}{r}\gamma^2\left(\partial_\varphi-\frac{i}{2}\sigma^{12}+\vk\partial_z-\frac{ieB}{2}r^2\right)+i\gamma^3\partial_z-m\bigg]\tpsi,
\label{eq:diracrot}
\end{align}
where we have defined $\tpsi=S^{-1}\psi$. The explicit temporal spin term cancels under this transformation, while the angular contribution generates the usual radial connection term. Indeed, using $\gamma^2\sigma^{12}=i\gamma^1$, the previous expression \eqref{eq:diracrot} can equivalently be written as
\begin{equation*}
0=\bigg[i\gamma^0\left(\partial_t-\Omega(\partial_\varphi+\vk\partial_z)\right)+i\gamma^1\left(\partial_r+\frac{1}{2r}\right)+\frac{i}{r}\gamma^2\left(\partial_\varphi+\vk\partial_z-\frac{ieB}{2}r^2\right)+i\gamma^3\partial_z-m\bigg]\tpsi.
\end{equation*}

This form makes the role of the dislocation crystal-clear. The parameter $\vk$ enters through the combination $\partial_\varphi+\vk\partial_z$, and hence an ansatz that separates the longitudinal and angular parts will introduce the longitudinal momentum into the angular sector of the radial problem. The same combination appears in the term proportional to $\Omega$, meaning that even the rotational energy will gain an extra contribution from the longitudinal momentum through the dislocation parameter. Note also that the spinor rotation affects also the angular part of the boundary condition: in fact, since $S(\varphi+2\pi)=-S(\varphi)$, a spinor $\psi$ that is periodic in the original Cartesian frame will correspond to an antiperiodic $\tpsi$. The angular dependence of the separated modes must respect the boundary condition obtained in this way.

\section{Mode solutions of the Dirac equation}
\label{sec:modes}

We now solve \eqref{eq:diracrot}. We use the Dirac representation of the gamma matrices,
\begin{equation*}
\setlength{\arraycolsep}{2.5pt}
\gamma^0=\begin{pmatrix}1&0&0&0\\0&1&0&0\\0&0&-1&0\\0&0&0&-1\end{pmatrix},\;
\gamma^1=\begin{pmatrix}0&0&0&1\\0&0&1&0\\0&-1&0&0\\-1&0&0&0\end{pmatrix},\;
\gamma^2=\begin{pmatrix}0&0&0&-i\\0&0&i&0\\0&i&0&0\\-i&0&0&0\end{pmatrix},\;
\gamma^3=\begin{pmatrix}0&0&1&0\\0&0&0&-1\\-1&0&0&0\\0&1&0&0\end{pmatrix}\,,
\end{equation*}
with $\sigma^{ij}=\frac{i}{2}\left[\gamma^i,\gamma^j\right]$. We use the separation ansatz
\begin{equation*}
\tilde\psi=e^{-iEt}e^{ip_zz}e^{i\mu\varphi}\times
\begin{pmatrix}u_+\left(r\right)\\u_-\left(r\right)\\v_+\left(r\right)\\v_-\left(r\right)\end{pmatrix}\,,
\end{equation*}
which diagonalises the mutually commuting generators $\{\hat H=i\partial_t,\;\hat P_z=-i\partial_z,\;\hat J_z=-i\partial_\varphi\,\}$. These generators are expressed in terms of the transformed spinor frame, where the generator of shifts in $\varphi$, spin included, reduces to $-i\partial_\varphi$. In the original (Cartesian) frame, the same operator contains an additional spin contribution $\sigma^{12}/2$, which has been absorbed in the $S$-transformation; the ``usual'' angular factor can be restored through a transformation back to the original un-tilded frame (see for example \cite{Schluter:1983}). Thus, $\mu$ indicates the angular quantum number of the mode. For $\vk=0$ this operator is the total angular momentum, while for $\vk\ne0$ it acts at fixed $z$ and generates a screw-type motion rather than a rotation around the axis.

We choose the modes to be eigenstates of the operator $\hat S_3$ \cite{Sokolov:1986,Bagrov:1990} defined by
\begin{equation}
\hat S_3=\gamma^0\,\sigma^{12}+\gamma^5\frac{p_z}{m},
\label{eq:S3}
\end{equation}
which characterises the transverse polarisation for motion in the plane orthogonal to the $z$ axis. Thus
\begin{equation}
\hat S_3\psi=\pm\sqrt{1+\frac{p_z^2}{m^2}}\,\psi=s_\pm\psi\,.
\label{eq:S3eig}
\end{equation}

The corresponding spinors can therefore be written as
\begin{equation}
\tilde\psi_\pm=e^{-iEt}e^{ip_zz}e^{i\mu\varphi}\times
\begin{pmatrix}u_+(r)\\u_-(r)\\\frac{p_z}{m}\frac{1}{1+s_\pm}u_+(r)\\-\frac{p_z}{m}\frac{1}{1-s_\pm}u_-(r)\end{pmatrix}\,.
\label{eq:spinor}
\end{equation}

We use a component parametrisation that assumes nonzero mass and longitudinal momentum, while for vanishing longitudinal momentum, a nonsingular basis is chosen directly in the eigenspaces of the polarisation operator; transforming then back to the original spinor frame gives
\begin{equation}
\psi_\pm\left(t,r,\varphi,z\right)=e^{-iEt}e^{ip_zz}\times
\begin{pmatrix}
e^{i(\nu_+-\vk p_z)\varphi}\times u_+(r)\\
e^{i(\nu_--\vk p_z)\varphi}\times u_-(r)\\
e^{i(\nu_+-\vk p_z)\varphi}\times\frac{p_z}{m}\frac{1}{1+s_\pm}u_+(r)\\
-e^{i(\nu_--\vk p_z)\varphi}\times\frac{p_z}{m}\frac{1}{1-s_\pm}u_-(r)
\end{pmatrix}\,.
\label{eq:spinororig}
\end{equation}
with
\begin{equation}
\nu_\pm=p_z\vk+\mu\mp\frac12\,,
\label{eq:nupm}
\end{equation}
implying $\nu_-=\nu_++1$.

Substitution of the separation ansatz into the Dirac equation gives a system of four coupled, first-order differential equations for the four radial components:
\begin{equation}
\begin{cases}
\left[E+\Omega(\mu+\vk p_z)-m\right]u_\pm&=\pm p_zv_\pm-i\left(\frac{d}{dr}\pm\frac{\nu_\mp}{r}\mp\frac{eBr}{2}\right)v_\mp\,,\\
\left[E+\Omega(\mu+\vk p_z)+m\right]v_\pm&=\pm p_zu_\pm-i\left(\frac{d}{dr}\pm\frac{\nu_\mp}{r}\mp\frac{eBr}{2}\right)u_\mp\,.
\end{cases}
\label{eq:firstorder}
\end{equation}

These first-order relations will also be needed to select compatible component behaviours at the defect axis. Eliminating the lower components yields the following second-order radial equations
\begin{equation}
0=u_\pm''+\frac1r u_\pm'+\left[\eps^2-\frac{1}{r^2}\nu_\pm^2-\frac{r^2}{4}e^2B^2+eB\left(\nu_\pm+q\right)\right]u_\pm
\label{eq:radial}
\end{equation}
where $q=\pm1$ (according to $u_\pm$) and we will assume, in the following, $eB>0$. The equations for $v_\pm$ take the same form as those for $u_\pm$. Here
\begin{align}
\eps^2&=\left(E+\mu\Omega+\vk p_z\Omega\right)^2-m^2-p_z^2\nonumber\\
&=\left(E+\Omega\left(\nu_\pm\pm1/2\right)\right)^2-m^2-p_z^2\,.
\label{eq:eps}
\end{align}

For $\vk=0$, identifying $\nu_\pm\to\ell_\pm$ and $\pm1/2\to s_z$ reproduces the known rotational shift of the energy. We choose the spin structure for which the original spinor \eqref{eq:spinororig}, expressed in the Cartesian frame, is periodic under $\varphi\to\varphi+2\pi$ at fixed $z$. The angular quantum numbers therefore satisfy
\begin{equation}
\ell_\pm=\mu\mp\frac12\in\mathbb{Z}\,.
\label{eq:ell}
\end{equation}

This condition implies $\mu\in\mathbb{Z}+\frac12$ while the shifted indices $\nu_\pm=\ell_\pm+\vk p_z$ are not needed to be (half-)integers.

Equation \eqref{eq:radial} is of confluent-hypergeometric type. In the parametrisation of (18), p.~251, vol.~1 of Bateman's \emph{Higher Transcendental Functions} \cite{Bateman:1953}, it corresponds to
\begin{equation}
\mathcal{A}=0,\quad \mathcal{B}=1,\quad \varrho=2,\quad \mathcal{D}=-e^2B^2/4,\quad \mathcal{G}=\eps^2+eB(\nu_\pm+q),\quad \mathcal{K}=-\nu_\pm^2.
\label{eq:bateman}
\end{equation}

With these parameters, the radial solutions can be expressed in terms of confluent hypergeometric functions. For noninteger $|\nu_\pm|$, the general scalar solution is
\begin{align}
u_\pm(r)={}&e^{-eBr^2/4}r^{|\nu_\pm|}\nonumber\\
&\times\Bigg[c_1\,\Fone\left(-\frac{\eps^2}{2eB}+\frac{1-q}{2}+\frac{|\nu_\pm|-\nu_\pm}{2};1+|\nu_\pm|;\frac{eBr^2}{2}\right)\nonumber\\
&\quad+c_2r^{-2|\nu_\pm|}\,\Fone\left(-\frac{\eps^2}{2eB}+\frac{1-q}{2}-\frac{|\nu_\pm|+\nu_\pm}{2};1-|\nu_\pm|;\frac{eBr^2}{2}\right)\Bigg].
\label{eq:gensol}
\end{align}
where $\Fone(a;b;x)$ are confluent hypergeometric functions (Kummer functions of the first kind), and $c_1$, $c_2$ are integration constants.

Integer values of $\nu_\pm$ must be taken into account cautiously. When $|\nu_\pm|=0$, the two independent parts of the solution \eqref{eq:gensol} collapse to a single expression. Similarly, for positive integer values of $|\nu_\pm|$, the second parameter of the second hypergeometric function in \eqref{eq:gensol}, $1-|\nu_\pm|$, becomes a \emph{nonpositive integer}, and the expression could be ill-defined. In these cases, one should instead obtain a second independent solution from the rescaled linear combination of the two branches; this second solution generally contains logarithmic terms and is certainly logarithmic near the axis when $\nu_\pm=0$. The first hypergeometric solution in \eqref{eq:gensol} remains instead well defined. Most notably, the integer cases include the ordinary Landau problem in the absence of the dislocation.

Near the axis, each component in \eqref{eq:gensol} has a regular branch, $\sim r^{|\nu_\pm|}$, and a singular one, $\sim r^{-|\nu_\pm|}$, which is square-integrable only for $|\nu_\pm|<1$. Since $\nu_-=\nu_++1$, the conditions $|\nu_+|<1$ and $|\nu_-|<1$ hold together only for $-1<\nu_+<0$, which we define to be the \emph{critical channel}. Outside this channel, normalisability alone selects the admissible solution; inside it, two normalisable choices remain.

The constants entering the different spinor components are related by the coupled system \eqref{eq:firstorder} and, as a consequence, it should be understood that only an axis condition on the full spinor can select the admissible radial branches. In the present case, we impose the plus components to be bounded, and maintain the companion components required by the first order system \eqref{eq:firstorder}; in the critical channel this corresponds to choose a self-adjoint extension, as for Dirac fermions in an Aharonov--Bohm flux \cite{deSousaGerbert:1989prd,Alford:1989,Hagen:1990,Kay:1991}. In \eqref{eq:gensol}, this selects $c_2=0$, except for the minus components in the critical channel $-1<\nu_+<0$, for which $c_1=0$\footnote{The role of \eqref{eq:firstorder} is well illustrated by the $\nu_+=-1/2$ case, for which $\nu_-=1/2$. Near the axis, the relevant radial operators reduce at leading order to $d/dr+1/(2r)$, which maps $\sqrt r$ to $1/\sqrt r$; the magnetic terms are subleading. Using the polarisation relations above, \eqref{eq:firstorder} therefore pairs $u_+\sim\sqrt r$ with $u_-\sim1/\sqrt r$ (or the other way around, $u_-\sim\sqrt r$ with $u_+\sim1/\sqrt r$). This pairing has a finite norm near the axis, given that the singular component contributes $r|1/\sqrt r|^2\,dr=dr$. As a consequence, the sole normalisability cannot select among them. This ambiguity appears in the entire critical channel $-1<\nu_+<0$. Our prescription maintains the bounded plus components and their minus companions, which diverge at the axis but remain square-integrable.}. The surviving coefficients are component-dependent, with their relative amplitudes constrained by \eqref{eq:firstorder}.

The axis prescription is also the point where torsion would come into play. In the geometric theory of defects, the screw dislocation is flat, the related torsion is entirely concentrated on the axis, $T^3=d\theta^3=-2\pi\vk\,\delta^{(2)}(x,y)\,dx\wedge dy$, and its flux coincides with the Burgers vector \cite{Katanaev:1992,Puntigam:1997,Tod:1994}. Away from the axis, the connection used here does not receive any contribution from the defect, and the shift $\nu_\pm=\ell_\pm+\vk p_z$ turns out to reflect the holonomy associated with this torsion flux, an analogue of the momentum-dependent flux that characterises dislocations in topological insulators and in Dirac and Weyl semimetals \cite{Ran:2009,Sumiyoshi:2016,Chernodub:2017prb}. A Dirac field minimally coupled to a Riemann--Cartan connection feels this torsion only through its totally antisymmetric part \cite{Hehl:1976,Shapiro:2002}. For a screw dislocation, this torsion component does not vanish: its axial vector, $S^\mu\propto\epsilon^{\mu\nu\rho\sigma}T_{\nu\rho\sigma}$, has only a time component and generates a term proportional to $\vk\,\delta^{(2)}(x,y)\,\gamma^0\gamma^5$, localised on the axis; this term does not change mode equations for $r>0$ and can affect only the axis condition, that is the choice of self-adjoint extension in the critical channel $-1<\nu_+<0$. A model of a finite-size core, similar to what happens for flux tubes of finite width, \corr{determines which behaviour is realised. For a hollow core of radius $L$ with bag conditions at $r=L$ (Sec.~\ref{sec:core}), where the torsion lies entirely in the excluded region and the choice is fixed by the bag condition alone,  the limit $L\to0$ gives bounded plus components for $J<0$ and minus components for $J>0$, where $J=\nu_++1/2$, while a filled core, where the axial term acts with a finite strength, could select a different behaviour. Our prescription is therefore the thin-core limit for $-1<\nu_+<-1/2$ and an idealisation for $-1/2<\nu_+<0$, which we keep because it gives a simple spectrum in the whole channel. The other choice is worked out in Sec.~\ref{sec:minusbounded}.}

For the unbounded Landau reference problem, square-integrability is also required at infinity. At large distance, one gets
\begin{equation}
u_\pm\sim\frac{\Gamma\left(1+|\nu_\pm|\right)}{\Gamma\left(-\frac{\eps^2}{2eB}+\frac{1-q}{2}+\frac{|\nu_\pm|-\nu_\pm}{2}\right)}e^{\frac14Ber^2}r^{-\frac{\eps^2}{Be}-\nu_\pm-q-1}+\text{regular terms as }r\to\infty,
\label{eq:asym}
\end{equation}
which is regular as far as
\begin{equation}
-\frac{\eps^2}{2eB}+\frac{1-q}{2}+\frac{|\nu_\pm|-\nu_\pm}{2}=-n,\qquad n\in\mathbb{N}_0,
\label{eq:quant}
\end{equation}
so that we can finally write the solution as
\begin{equation}
u_\pm(r)=c_1e^{-\frac14eBr^2}r^{|\nu_\pm|}\,\Fone\left(-n;1+|\nu_\pm|;\frac{eBr^2}{2}\right)\propto e^{-\frac14eBr^2}r^{|\nu_\pm|}\,L_n^{|\nu_\pm|}\left[\frac{eBr^2}{2}\right]
\label{eq:laguerre}
\end{equation}
where $L_n^{|\nu_\pm|}$ is a generalised Laguerre polynomial of degree $n$. For the minus components in the critical channel $-1<\nu_+<0$, these formulae are understood with $|\nu_-|$ replaced by $-\nu_-$ and with $c_2$ as the surviving coefficient, consistently with the axis prescription stated above. The polynomial degrees and relative amplitudes of paired components must still satisfy \eqref{eq:firstorder}. For $\nu_+\ge0$, the minus-component polynomial has one degree less than the plus-component polynomial, and the minus components vanish when the plus-component polynomial has degree zero. For $\nu_+<0$, the degrees coincide.

Notice that we will not need to impose any requirement of regularity at infinity, because in the present, rigidly rotating, case the system must be confined in a finite cylindrical domain due to causality. A co-rotating observer at radius $R$ has tangential speed $v_{\mathrm{tan}}=|\Omega|R$. Requiring the observer to remain timelike gives
\begin{equation}
1-\Omega^2R^2>0\qquad\Longleftrightarrow\qquad|\Omega|R<1.
\label{eq:causality}
\end{equation}
When considering this finite domain, the axis prescription and the boundary condition at the cylindrical wall can fully determine the spectrum: in this respect, the polynomial condition \eqref{eq:quant}, which belongs to the unbounded problem, cannot be imposed in addition to the wall condition.

\subsection{Alternative derivation of the radial quantisation condition}
\label{sec:alternative}

For completeness, we rederive the same quantisation condition using an alternative basis of solutions. As done in the previous section, we will assume $eB>0$. A symbolic solution of the radial equation can be expressed as
\begin{equation}
u_\pm(r)=e^{-eBr^2/4}r^{\nu_\pm}\Bigg[c_1U\left(-\frac{\eps^2}{2eB}+\frac{1-q}{2};1+\nu_\pm;\frac{eBr^2}{2}\right)+c_2L^{\nu_\pm}_{\frac{\eps^2}{2eB}-\frac{1-q}{2}}\left(\frac{eBr^2}{2}\right)\Bigg],
\label{eq:UL}
\end{equation}
where $U$ is a Kummer function of the second kind and $L$ is a generalised Laguerre function, whose degree is not supposed to be necessarily an integer. The convention links again $q=+1$ to the plus components and $q=-1$ otherwise. The same expressions apply to $v_\pm$, with constant coefficients constrained by the system \eqref{eq:firstorder}. The two representations \eqref{eq:UL} and \eqref{eq:gensol} are equivalent, but the singular and regular contributions are distributed differently between their independent solutions.

We first examine the full solution \eqref{eq:UL} at the axis to identify possible candidates of energy conditions, and then check the corresponding behaviour at infinity. As already observed in the previous section, for some limiting cases the two radial branches appearing in \eqref{eq:UL} are not independent, and it is understood that a second independent solution must be identified through an appropriate limiting construction.

For noninteger $\nu_\pm$, the behaviour near the axis, $r\to0$, is
\begin{align}
u_\pm(r)={}&r^{\nu_\pm}\Bigg[c_1\frac{\Gamma(-\nu_\pm)}{\Gamma\left(-\frac{\eps^2}{2eB}+\frac{1-q}{2}-\nu_\pm\right)}+c_2L^{\nu_\pm}_{\frac{\eps^2}{2eB}-\frac{1-q}{2}}(0)\Bigg]\left[1+O(r^2)\right]\nonumber\\
&+c_1\left(\frac{eB}{2}\right)^{-\nu_\pm}\frac{\Gamma(\nu_\pm)}{\Gamma\left(-\frac{\eps^2}{2eB}+\frac{1-q}{2}\right)}r^{-\nu_\pm}\left[1+O(r^2)\right].
\label{eq:axis}
\end{align}

For integer $\nu_\pm$, this expression is understood as a suitable limit, which also accounts for possible logarithmic terms. The requirement of bounded spinor components translates into vanishing conditions on the coefficients appearing in front of $r^{-\nu_\pm}$ when $\nu_\pm>0$, and in front of $r^{\nu_\pm}$ when $\nu_\pm<0$. For the contributions coming from the limit of the function U, the unwanted behaviour disappears for
\begin{equation}
-\frac{\eps^2}{2eB}+\frac{1-q}{2}=-n,\qquad n\in\mathbb{N}_0,\qquad\nu_\pm\ge0\,,
\label{eq:condpos}
\end{equation}
or
\begin{equation}
-\frac{\eps^2}{2eB}+\frac{1-q}{2}-\nu_\pm=-n,\qquad n\in\mathbb{N}_0,\qquad\nu_\pm<0\,.
\label{eq:condneg}
\end{equation}

At $\nu_\pm=0$, \eqref{eq:condpos} eliminates the logarithmic branch. These candidates can be expressed collectively as
\begin{equation}
\frac{\eps^2}{2eB}=n+\frac{1-q}{2}+\frac{|\nu_\pm|-\nu_\pm}{2},\qquad n\in\mathbb{N}_0.
\label{eq:condall}
\end{equation}

Note that for $\nu_\pm<0$, the coefficient of $r^{\nu_\pm}$ contains both the contributions from the limits of the two starting solutions $U$ and $L$. Notice also that in this case $L^{\nu_\pm}_{\frac{\eps^2}{2eB}-\frac{1-q}{2}}(0)=L^{\nu_\pm}_{n-\nu_\pm}(0)$ which, for $\nu_\pm\in\mathbb{Z}$, vanishes.

The critical channel $-1<\nu_+<0$ requires again a separate discussion, and must follow the axis prescription specified in the previous section, with the component pairings as required by \eqref{eq:firstorder}. The plus components are bounded, whereas their minus counterparts behave as $r^{-\nu_-}$, with $0<\nu_-<1$. For these minus components, the coefficient of $r^{\nu_-}$ is removed. For the $U$ contribution, this gives the condition
\begin{equation}
-\frac{\eps^2}{2eB}+1-\nu_-=-n,\qquad n\in\mathbb{N}_0.
\label{eq:critminus}
\end{equation}
Since $\nu_-=\nu_++1$, this agrees with the plus-component condition, and both give
\begin{equation}
\frac{\eps^2}{2eB}=n-\nu_+,\qquad n\in\mathbb{N}_0,\qquad-1<\nu_+<0.
\label{eq:critboth}
\end{equation}
Thus, for the critical minus components, $|\nu_-|$ in \eqref{eq:condall} is replaced by $-\nu_-$.

At this stage, however, the energy is still not fixed by the condition at the origin on the full solution. The large-$r$ condition, therefore, turns out to be still necessary to establish which choices give admissible unbounded modes. Using the properties of the $\Gamma$ functions,
\begin{equation}
\frac{1}{\Gamma\left(\frac{\eps^2}{2eB}+\frac{1+q}{2}\right)\Gamma\left(-\frac{\eps^2}{2eB}+\frac{1-q}{2}\right)}=\frac1\pi\cos\left[\pi\left(\frac{\eps^2}{2eB}+\frac q2\right)\right]\,,
\label{eq:reflection}
\end{equation}
the large-$r$ expansion can be written as
\begin{align}
u_\pm(r)={}&\frac{c_2}{\pi}\,e^{eBr^2/4}\cos\left[\pi\left(\frac{\eps^2}{2eB}+\frac q2\right)\right]\Gamma\left(\frac{\eps^2}{2eB}+\frac{1+q}{2}+\nu_\pm\right)\nonumber\\
&\times r^{\nu_\pm}\left(\frac{eBr^2}{2}\right)^{-\frac{\eps^2}{2eB}-\frac{1+q}{2}-\nu_\pm}\left[1+O(r^{-2})\right]+\text{exponentially decaying terms}\,.
\label{eq:larger}
\end{align}

The growing term comes from the Laguerre-function contribution; the $U$ contribution, including the Gaussian prefactor, decays exponentially. At the values in \eqref{eq:condpos}, the cosine becomes $\cos[\pi(n+1/2)]=0$, so the growing term disappears; both the initially independent radial branches then reduce to proportional Laguerre polynomials.

For noninteger $\nu_\pm<0$, the values in \eqref{eq:condneg} are not generally enough to make the cosine vanishing, although they eliminate the unwanted $r^{\nu_\pm}$ term in the $U$ contribution. The axis condition then requires $c_2=0$, since the Laguerre function has a nonzero value at the origin, with the surviving $U$ contribution decaying at infinity. The same argument applies to the critical minus components with their prescribed $r^{-\nu_-}$ behaviour. Integer-index cases follow by the appropriate limits.

On the other hand, an admissible choice of coefficients in the origin at other energies cannot supply additional normalisable modes. A nonzero contribution of the Laguerre type either retains its growing term or, when decaying, is proportional to the $U$ contribution. In the latter case it cannot cancel the unwanted axis behaviour without cancelling the entire scalar solution. The conditions imposed at the axis and at infinity therefore confirm \eqref{eq:condall}, with suitable modifications for the critical minus components.

The polynomial profiles follow directly from the identities
\begin{align}
U\left(-n;1+\nu_\pm;\frac{eBr^2}{2}\right)&=(-1)^nn!\,L_n^{\nu_\pm}\left(\frac{eBr^2}{2}\right),\nonumber\\
U\left(\nu_\pm-n;1+\nu_\pm;\frac{eBr^2}{2}\right)&=\left(\frac{eBr^2}{2}\right)^{-\nu_\pm}(-1)^nn!\,L_n^{-\nu_\pm}\left(\frac{eBr^2}{2}\right).
\label{eq:identities}
\end{align}
Absorbing the constant factors into the radial amplitudes, the selected profiles can therefore be written as
\begin{equation}
u_\pm(r)=\tilde A\,e^{-eBr^2/4}
\begin{cases}
r^{-\nu_-}L_n^{-\nu_-}\left(\dfrac{eBr^2}{2}\right), & \text{(minus component in the critical channel)},\\
r^{|\nu_\pm|}L_n^{|\nu_\pm|}\left(\dfrac{eBr^2}{2}\right), & \text{(otherwise)}.
\end{cases}
\label{eq:profiles}
\end{equation}
The polynomial degrees and relative amplitudes of paired components remain constrained by \eqref{eq:firstorder}. For $\nu_+\ge0$, the polynomial related to the minus component has one degree less than the plus component companion; as a trivial consequence, when the latter is a polynomial of degree zero, the minus components vanish. For $\nu_+<0$, the paired degrees coincide.

For convenience, each scalar profile may be assigned unit radial norm. For the bounded profiles, this gives
\begin{align}
1&=|\tilde A|^2\int_0^\infty r\,dr\,e^{-eBr^2/2}r^{2|\nu_\pm|}\left[L_n^{|\nu_\pm|}\left(\frac{eBr^2}{2}\right)\right]^2\nonumber\\
&=\frac{|\tilde A|^2}{2}\left(\frac{2}{eB}\right)^{1+|\nu_\pm|}\frac{\Gamma(n+|\nu_\pm|+1)}{n!},
\label{eq:norm}
\end{align}
and hence
\begin{equation}
|\tilde A|^2=2\left(\frac{eB}{2}\right)^{1+|\nu_\pm|}\frac{n!}{\Gamma(n+|\nu_\pm|+1)}.
\label{eq:amp}
\end{equation}
For the critical minus profiles, the same expressions apply after replacing $|\nu_-|$ by $-\nu_-$. The integral remains finite because $-\nu_->-1$. These factors normalise each radial profile separately: it is the system \eqref{eq:firstorder} that fixes the relative component amplitudes, while the Dirac inner product sets the normalisation of the full spinor. At fixed angular and longitudinal quantum numbers, radial orthogonality follows from the corresponding orthogonality relations of the polynomials of the Laguerre type.

{\color{corrcolor}
\subsection{Alternative axis condition in the critical channel}
\label{sec:minusbounded}

In the critical channel $-1<\nu_+<0$ one can instead require the minus components to be bounded, which selects $c_1=0$ for the plus and $c_2=0$ for the minus components in \eqref{eq:gensol}. With $D_+\equiv d/dr-\nu_+/r+eBr/2$, the operator that generates the minus components from the plus ones in \eqref{eq:firstorder}, the solution is
\begin{align}
u_+(r)&=A\,e^{-eBr^2/4}\,r^{\nu_+}\,\Fone\left(-\frac{\eps^2}{2eB};1+\nu_+;\frac{eBr^2}{2}\right),\nonumber\\
D_+u_+(r)&=-\frac{A\,\eps^2}{2(1+\nu_+)}\,e^{-eBr^2/4}\,r^{\nu_-}\,\Fone\left(1-\frac{\eps^2}{2eB};1+\nu_-;\frac{eBr^2}{2}\right).
\label{eq:minusbounded}
\end{align}
The plus components diverge as $r^{\nu_+}$, but remain square-integrable. These are the expressions valid for $\nu_+\ge0$, continued to $\nu_+>-1$, while bounded plus components continue those with $\nu_+\le-1$. For $J\ne0$ these are the only two choices that do not introduce a length scale at the axis, while for $J=0$ the singular components of both branches behave as $r^{-1/2}$, so that any combination of the two is free of length scales.

In the unbounded problem, normalisability at infinity replaces \eqref{eq:critboth} with
\begin{equation}
\frac{\eps^2}{2eB}=n\in\mathbb{N}_0,\quad\;
u_+\propto e^{-eBr^2/4}\,r^{\nu_+}L_n^{\nu_+}\left(\frac{eBr^2}{2}\right),\quad\;
u_-\propto e^{-eBr^2/4}\,r^{\nu_-}L_{n-1}^{\nu_-}\left(\frac{eBr^2}{2}\right),
\label{eq:critother}
\end{equation}
and \eqref{eq:amp} holds for $u_+$ with $|\nu_+|$ replaced by $\nu_+$. For $n\ge1$ both polarisations are present. For $n=0$ the minus components vanish, and
\begin{equation}
u_+\propto r^{\nu_+}e^{-eBr^2/4},\qquad u_-=v_-=0,\qquad\eps=0,\qquad E+\Omega J=m\,s_\pm,
\label{eq:axiszero}
\end{equation}
is a zero mode, with one state for each sign of the inertial energy, as in the lowest Landau level.}

\section{Spectrum and quantisation}
\label{sec:spectrum}

\begin{figure}[t]
\color{corrcolor}
\centering
\includegraphics[width=\textwidth]{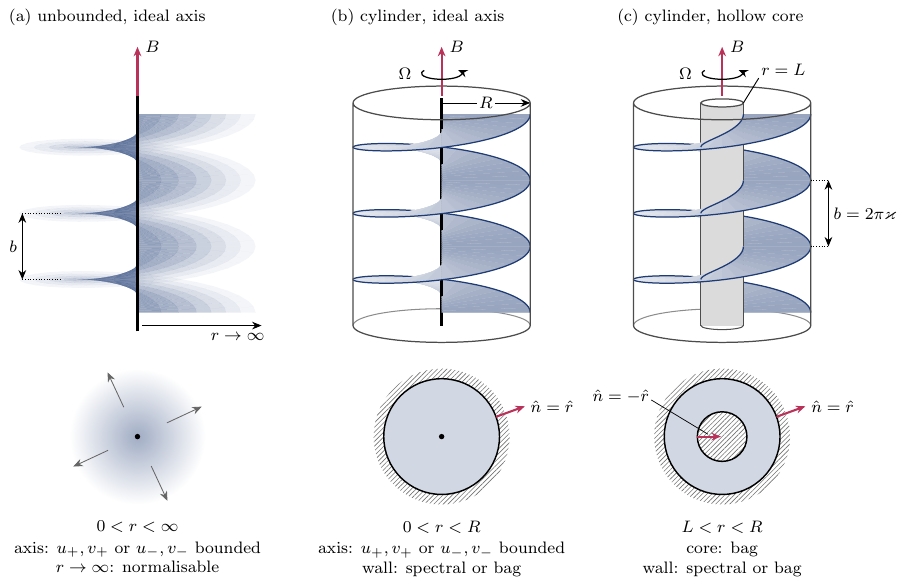}
\caption{The different geometries considered in the paper. The helical surface shows the screw dislocation: a complete turn around the axis gives a displacement $b=2\pi\vk$ along it. (a) Unbounded space. (b) Cylinder of radius $R$ with an ideal axis. (c) Cylinder with a hollow core of radius $L$. Below: cross-sections, with the outward normals $\hat n$ of the bag condition, and the conditions to be specified. The one at the ideal axis is needed only for $-1<\nu_+<0$.}
\label{fig:geometry}
\end{figure}

We now discuss the spectrum and the associated quantum numbers, starting from the standard Landau problem and then introducing the screw dislocation and rotation. \corr{Fig.~\ref{fig:geometry} shows the situations that we consider: unbounded space (Secs.~\ref{sec:landau} and~\ref{sec:unbounded}) and a cylinder (Secs.~\ref{sec:finiteR} and~\ref{sec:bag}), both with an ideal axis, and a cylinder with a hollow core (Sec.~\ref{sec:core}).}

\subsection{Landau quantisation: \texorpdfstring{$\Omega=0$ and $\vk=0$}{Omega = 0 and kappa = 0}}
\label{sec:landau}

As a first consistency check, we recover the standard relativistic Landau spectrum for a Dirac fermion in a uniform magnetic field \cite{Rabi:1928,Johnson:1949}. We therefore set $\Omega=0$ and $\vk=0$. In this case, we assume that the system is not confined, so in cylindrical coordinates $r$ runs from $r=0$ to $r\to\infty$. We have seen that requiring the solutions to be well behaved at the origin and at infinity implies the quantisation conditions \eqref{eq:quant}.

Setting $\Omega=0$ and $\vk=0$ in \eqref{eq:eps} gives
\begin{equation}
\eps^2=E^2-m^2-p_z^2.
\label{eq:eps0}
\end{equation}

For $\vk=0$, relations \eqref{eq:nupm} and \eqref{eq:ell} imply that $\nu_\pm\in\mathbb{Z}$. Then, using \eqref{eq:quant} (or equivalently \eqref{eq:condall}) yields
\begin{align}
E^2&=eB\underbrace{\left(2n+(1-q)+(|\nu_\pm|-\nu_\pm)\right)}_{\text{even, non negative integer }=\,2j}+m^2+p_z^2
\label{eq:landau1}\\
&=2eBj+m^2+p_z^2
\label{eq:landau2}
\end{align}
with $\{n,j\}\in\mathbb{N}_0$. The lowest level, $j=0$, is obtained only for $n=0$ and $q=+1$. \corr{The components $u_+$ and $u_-$ belong to the same spinor: the multiplicity comes from the two polarisations $s_\pm$. For $j=0$ the minus components vanish, \eqref{eq:firstorder} requires $E=m\,s_\pm$, and only one polarisation survives for each sign of the energy \cite{Aharonov:1979}. For $j>0$ both are allowed, giving the multiplicity}
\begin{equation}
d_j=2-\delta_{0j}.
\label{eq:mult}
\end{equation}
In principle, $\nu_\pm$ may take any integer value, that is $\nu_\pm\in\mathbb{Z}$. However, if the system is confined (as it is usually assumed in Landau level calculations) the value of $\nu_\pm$ turns out to be bounded. The physical reason is that the peak $r_{\mathrm{peak}}$ of the fermion density distribution, for fixed quantum numbers, defines the (most probable) radius of the orbit of a fermion (with specified quantum numbers) or where a classical particle is expected to be found. A commonly used bulk localisation estimate \cite{Chen:2016} requires this peak to stay inside the cylinder, $r_{\mathrm{peak}}\le R$, for the lowest Landau level, \corr{which gives $0\le\nu_+\lesssim N$. For all the levels, the estimate becomes}
\begin{equation}
-j+\frac{1-q}{2}\le\nu_\pm\lesssim N-j+\frac{1-q}{2}\,,\qquad N=\left\lfloor\frac{eBS}{2\pi}\right\rfloor\,,
\label{eq:bound}
\end{equation}
where $S=\pi R^2$ is the transverse area of the system and the lower bound follows from minimising \eqref{eq:landau1} (taking into account the nonnegativity of the radial degree $n$). The ranges of the two indices are consistent with $\nu_-=\nu_++1$. However, the use of this estimate requires care. \corr{The shift $-j$ does not follow from the peak of the lowest level, but from requiring the centre of the orbit, $r_0^2=2\ell_B^2\left(\nu_++j+1/2\right)$ with $\ell_B=1/\sqrt{eB}$, to lie inside the cylinder. Orbits centred close to the wall are pushed to higher energies, so that each level keeps fewer orbitals; the loss is proportional to the perimeter and increases with the level (Sec.~\ref{sec:counting}). In addition, the estimate} assumes $R\gg1/\sqrt{eB}$ and a regime in which the Landau index is small compared with $N$, whereas one-loop quantities involve a sum over the full tower of modes. Higher radial modes may also have several density peaks. This estimate therefore does not replace the finite-radius boundary condition, which determines the spectrum in the confined problem, including its edge states \cite{Halperin:1982} (see also Sec.~\ref{sec:finiteR}).

\subsection{Unbounded spectrum with dislocation: \texorpdfstring{$\Omega=0$, $\vk\ne0$}{Omega = 0, kappa != 0}}
\label{sec:unbounded}

For $\vk\ne0$, the indices $\nu_\pm=\ell_\pm+\vk p_z$ become not integers, and \eqref{eq:condall} gives, for the plus components,
\begin{equation}
\frac{\eps^2}{2eB}=
\begin{cases}
n, & \nu_+\ge0,\\
n+|\nu_+|, & \nu_+<0,
\end{cases}
\qquad n\in\mathbb{N}_0\,.
\label{eq:unbounded}
\end{equation}
The states with $\nu_+\ge0$ still retain the Landau energies, independently of the dislocation, while for the near-axis states, $\nu_+<0$, the transverse energy depends on $p_z$, and at fixed $(n,\ell_+)$ one has
\begin{equation}
E^2=\left(p_z-eB\vk\right)^2+2eB\left(n-\ell_+\right)+m^2-\left(eB\vk\right)^2\,.
\label{eq:parabola}
\end{equation}
The dispersion relation for these states is a parabola centred at $p_z=eB\vk$ rather than at $p_z=0$, as if these modes felt an effective longitudinal vector potential $B\vk$, and the spectrum is not symmetric under $p_z\to-p_z$ even without rotation.

Following a given mode as $p_z$ grows (for $\vk>0$), its transverse energy decreases linearly from the level $n-\ell_+$, at $p_z=0$, until $\nu_+$ vanishes at $p_z=-\ell_+/\vk$, where the mode joins the Landau level $n$ and its dispersion becomes the standard one: the dislocation thus transfers near-axis modes from one Landau level to the next, one level for each unit of $\vk p_z$, as an Aharonov--Bohm flux $\vk p_z$ would do, and the entire spectrum is mapped into itself when $\vk p_z$ grows by one. This extends to the Dirac field the nonrelativistic analysis of \cite{Furtado:1999}.

\begin{figure}[t]
\color{corrcolor}
\centering
\includegraphics[width=\textwidth]{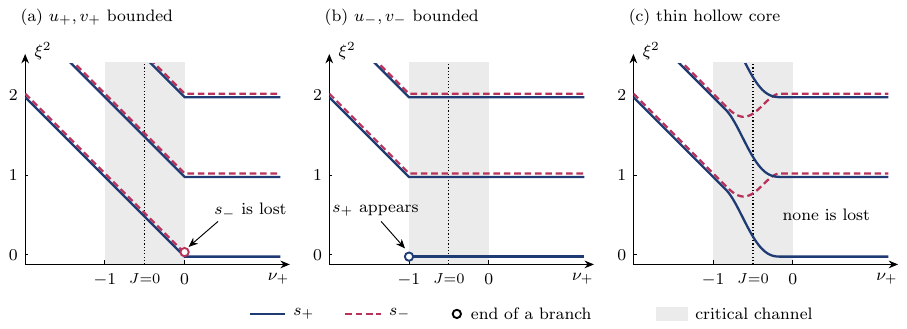}
\caption{Counting of the states near the critical channel in the unbounded problem, for $m>0$ and $E+\Omega J>0$; for $E+\Omega J<0$ the roles of $s_+$ and $s_-$ are exchanged. Each line is one state per channel; parallel lines are degenerate and are displaced for clarity. (a) Plus components bounded: the lines are given by \eqref{eq:unbounded}. Two states arrive at the lowest Landau level at $\nu_+=0$, but only $s_+$ continues. (b) Minus components bounded: the lines are given by \eqref{eq:unboundedother}. The zero mode \eqref{eq:axiszero}, with polarisation $s_+$, appears at $\nu_+=-1$. (c) Thin hollow core: the lines are those of (a) for $J<0$ and those of (b) for $J>0$, joined around $J=0$ by smooth curves that are only qualitative. The two polarisations separate there and no line is interrupted; the levels computed in a cylinder are shown in Fig.~\ref{fig:core}(a).}
\label{fig:counting}
\end{figure}

\corr{If instead the minus components are bounded in the critical channel (Sec.~\ref{sec:minusbounded}), \eqref{eq:unbounded} becomes
\begin{equation}
\frac{\eps^2}{2eB}=
\begin{cases}
n, & \nu_+>-1,\\
n+|\nu_+|, & \nu_+\le-1,
\end{cases}
\qquad n\in\mathbb{N}_0\,.
\label{eq:unboundedother}
\end{equation}
The Landau energies then extend to the whole critical channel, and the parabola \eqref{eq:parabola} ends at $\nu_+=-1$, where both polarisations of the branch $n$ join the level $n+1$. The two prescriptions also differ in the lowest Landau level. With the plus components bounded, two states, one per polarisation, reach it at $\nu_+=0$, but only one continues to $\nu_+>0$. With the minus components bounded, no state reaches it: the zero mode \eqref{eq:axiszero} appears at $\nu_+=-1$ and becomes an ordinary state of this level at $\nu_+=0$ (Fig.~\ref{fig:counting}(a) and (b)).}

\corr{In the thin-core limit (Sec.~\ref{sec:modes}) the first prescription applies for $J<0$ and the second for $J>0$. The linear decrease ends at $J=0$, where the two states of the level $n+1/2$ separate: one joins the Landau level $n$ and the other $n+1$. Each Landau level is thus filled with the multiplicity \eqref{eq:mult}, and no state is lost (Fig.~\ref{fig:counting}(c)).}

\subsection{Finite-radius quantisation with rotation and dislocation}
\label{sec:finiteR}

In the case of a system rotating with uniform angular velocity $\Omega$, as we commented before, the problem is restricted to a finite cylinder of radius $R$ such that $|\Omega|R<1$. The fermionic modes must therefore satisfy a boundary condition at $r=R$. We impose spectral boundary conditions following \cite{Ambrus:2016}, requiring in particular that the radial current vanishes at the wall for any pair\footnote{Due to charge conservation and to the axis prescriptions (no flux into or out of the defect axis), for a single stationary mode the radial current vanishes identically.} of modes $\psi_1$ and $\psi_2$,
\begin{equation}
\int_{-\infty}^{\infty}dz\int_0^{2\pi}d\varphi\,\bar\psi_1\gamma^{\hat r}\psi_2\Big|_{r=R}=0\,.
\label{eq:current}
\end{equation}
We implement this requirement by imposing, for each angular and longitudinal mode,
\begin{equation}
\begin{cases}
u_+(R)=v_+(R)=0, & J\ge0,\\
u_-(R)=v_-(R)=0, & J<0,
\end{cases}
\label{eq:wall}
\end{equation}
where $J\equiv\mu+\vk p_z=\nu_++1/2$ is the total angular momentum conjugate to rotations around the axis\footnote{The choice to assign the case $J=0$, corresponding to $\nu_+=-1/2$, to the plus components is simply a convention that completes the spectral prescription: it will be relevant only for discrete $p_z$, see for example the $\bar\theta=\pi$ case in Sec.~\ref{sec:pz}.}, the same combination that enters the rotational shift in \eqref{eq:eps}; for $\vk=0$, $J$ trivially reduces to $\mu$. The wall condition then becomes
\begin{equation}
0=
\begin{cases}
\Fone\left(-\xi^2+\dfrac{|\nu_+|-\nu_+}{2};1+|\nu_+|;\sigma^2\right), & J\ge0,\\
\Fone\left(-\xi^2+1+\dfrac{|\nu_-|-\nu_-}{2};1+|\nu_-|;\sigma^2\right), & J<0,\quad\nu_+\notin(-1,0),\\
\Fone\left(-\xi^2+1-\nu_-;1-\nu_-;\sigma^2\right), & J<0,\quad-1<\nu_+<0.
\end{cases}
\label{eq:kummer}
\end{equation}
where we have defined $\ell_B=\frac{1}{\sqrt{eB}}$, $\sigma^2=\frac{R^2}{2\ell_B^2}$ (the number of flux quanta through the cross-section, so that $N=\lfloor\sigma^2\rfloor$), $\xi=\frac{R\eps}{2\sigma}$, and the last line is, for completeness, the prescription for the minus components of the critical case. The positive zeros $\Upsilon_{n_R}$, $n_R=1,2,\dots$ of the Kummer functions in \eqref{eq:kummer} determine the radial spectrum. In terms of $\eps$, defined in \eqref{eq:eps}, we write
\begin{equation}
\eps\left(\Upsilon_{n_R},\nu_\pm\right)=\frac{2\sigma}{R}\xi\left(\Upsilon_{n_R},\nu_\pm\right).
\label{eq:epsroots}
\end{equation}
Besides these zeros, for $0\le J<1/2$, i.e.\ $-1/2\le\nu_+<0$, the spectrum contains the mode $u_+=v_+=0$, $u_-\propto r^{-\nu_-}e^{eBr^2/4}$, with $\eps=0$. It is square-integrable on the axis, since $\nu_-<1$, and satisfies $u_+(R)=v_+(R)=0$ identically, so it does not appear among the zeros of the first line of \eqref{eq:kummer}. It exists in a single channel, when the fractional part of $\vk p_z$ is at least $1/2$; its inertial energy is fixed by the polarisation, $E+\Omega J=-m\,s_\pm$, and, since $u_-$ grows as $e^{eBr^2/4}$, it is localised at the wall. \corr{The energy $\eps=0$ is exact only if the plus components are bounded at the axis; in the thin-core limit (Sec.~\ref{sec:modes}) it becomes exponentially small in $\sigma^2$, with $\xi^2\simeq3\times10^{-5}$ at $\nu_+=-1/4$ for $\sigma^2=12$.}

\begin{figure}[b]
\centering
\includegraphics[width=\textwidth]{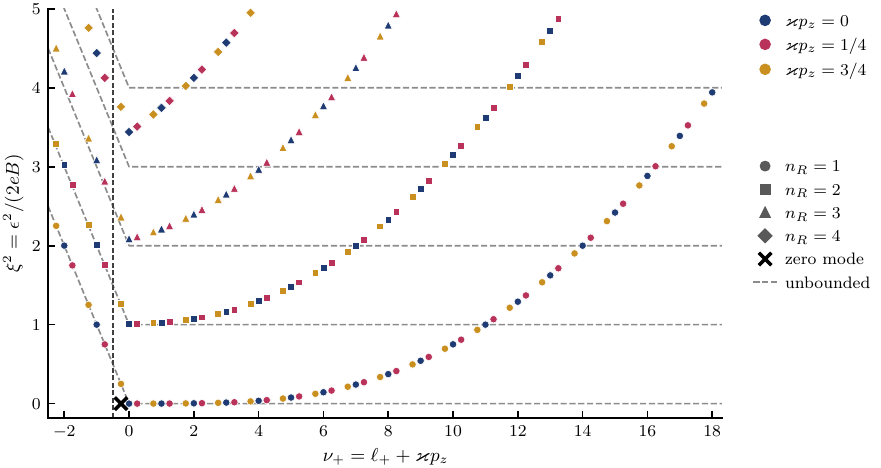}
\caption{Radial spectrum $\xi^2=\eps^2/(2eB)$ of a magnetised Dirac field in the screw-dislocated geometry with spectral boundary conditions, for $\sigma^2=eBR^2/2=12$. Colours correspond to $\vk p_z=0$, $1/4$, $3/4$; marker shapes give the positive roots of \eqref{eq:kummer}, $n_R=1,\dots,4$, in increasing order. Dashed grey lines are the unbounded levels: the departure from them, larger for higher $n_R$ and at large $\nu_+$, is a measure of the influence of the wall. The vertical line marks $\nu_+=-1/2$, where the wall condition switches component; the cross marks the exact zero mode, which among the values shown exists only for $\vk p_z=3/4$, at $\nu_+=-1/4$.}
\label{fig:radial}
\end{figure}

Fig.~\ref{fig:radial} shows the first four radial levels obtained from \eqref{eq:kummer} for $\sigma^2=12$, together with these zero modes. Since the dislocation enters the equation only through $\nu_+$, different values of $\vk p_z$ select different points on the same spectral branches, with $\nu_+$ taking values in $\mathbb{Z}+\vk p_z$. Dashed lines are for the levels of the unbounded system. As long as the modes are localised away from the wall, their energies are close to the corresponding energies of the unbounded problem. The difference however increases for higher levels, that in general are extended on a wider radial region: in particular, the wall becomes important when $\nu_+\gtrsim\sigma^2$, because the characteristic radius of the lowest level, $r\simeq\sqrt{2\nu_+}\,\ell_B$, reaches the cylinder limit. Using the finite-radius spectrum, it is possible to provide an estimate for $N=\lfloor\sigma^2\rfloor$: the number of angular channels with the first level lying below $\xi^2=1/2$ is approximately $N_{1/2}\simeq\sigma^2-0.55\,R/\ell_B$, which corresponds to a correction of roughly 20\% for $\sigma^2=12$ with respect to the initial estimate.

\corr{If the minus components are bounded at the axis, \eqref{eq:kummer} is replaced in the critical channel by
\begin{equation}
0=
\begin{cases}
\Fone\left(-\xi^2;1+\nu_+;\sigma^2\right), & 0\le J<\tfrac12,\\
\Fone\left(1-\xi^2;1+\nu_-;\sigma^2\right), & -\tfrac12<J<0.
\end{cases}
\label{eq:kummerother}
\end{equation}
The mode $u_+=v_+=0$ is no longer allowed, because its minus components diverge at the axis. For $-1/2<J<0$, instead, the mode \eqref{eq:axiszero} satisfies $u_-(R)=v_-(R)=0$ for any $R$, and is an exact zero mode. For $0\le J<1/2$ there is no exact zero mode: the lowest root is exponentially small, and contains, for each sign of the energy, the continuation of \eqref{eq:axiszero} and the state at the wall found above, with opposite polarisations (Fig.~\ref{fig:cases}).}

For $\Omega=0$ and $\vk=0$, one has $\nu_\pm=\ell_\pm\in\mathbb{Z}$, and the result reduces to that of \cite{Chen:2017}; for $\Omega\neq0$ and $\varkappa=0$, see also~\cite{ChenHuangMameda2024}.
For $\Omega\ne0$ and $\vk\ne0$, inverting \eqref{eq:eps} yields
\begin{equation}
E=-\left(\nu_\pm\pm\frac12\right)\Omega\pm\sqrt{\frac{4\sigma^2}{R^2}\xi^2_{\Upsilon_{n_R},\nu_\pm}+m^2+p_z^2}
\label{eq:energy}
\end{equation}
Here $\nu_\pm=p_z\vk+\ell_\pm$ and $\nu_\pm\pm1/2=J$, so both components share the same rotational shift, while the dislocation also enters the radial roots through $\nu_\pm$. The sign in front of the square root is that of the inertial energy $E+\Omega J$.

An important comment is due here. The boundary condition \eqref{eq:wall} is a \emph{spectral} condition: the component is fixed at $r=R$ and selected by the sign of $J$, that is by the angular channel; two consequences become then clear by examining Fig.~\ref{fig:radial}: firstly, the spectrum is discontinuous at $J=0$, that is, where the constrained component changes, in the same way as the spectral projector of a Dirac operator coupled to a flat gauge field, whose role is here played by $\vk p_z$~\cite{Kimura:2026}; for the first four levels represented in the figure (for $\sigma^2=12$), the corresponding jumps between left and right branches are given by $2\times10^{-4}$, $0.011$, $0.092$ and $0.27$: the jump is negligible for localised states in the bulk, and increases as the radial level. Secondly, the zero modes exist only because their plus components identically vanish. A local alternative to spectral conditions is to assume MIT bag conditions at the boundary \cite{Chodos:1974}, $(i\,n_\mu\gamma^\mu\psi=\psi)|_{r=R}$, with \corr{$n^\mu$ the outward unit normal,} that, for any $J$, links $u_+$ with $v_-$ and $u_-$ with $v_+$ at $r=R$. This condition produces a spectrum \corr{continuous at $J=0$} and excludes the zero modes, but on the other hand it couples the two $\hat S_3$ eigenspaces; polarisation degeneracy is removed from the wall and the radial levels start to depend from $mR$ apart from $\nu_+$. For localised states away from the boundary, the two conditions produce the same levels, modulo exponentially suppressed corrections. In both cases, the dislocation enters only through $\nu_+$.

\begin{figure}[t]
\color{corrcolor}
\centering
\includegraphics[width=\textwidth]{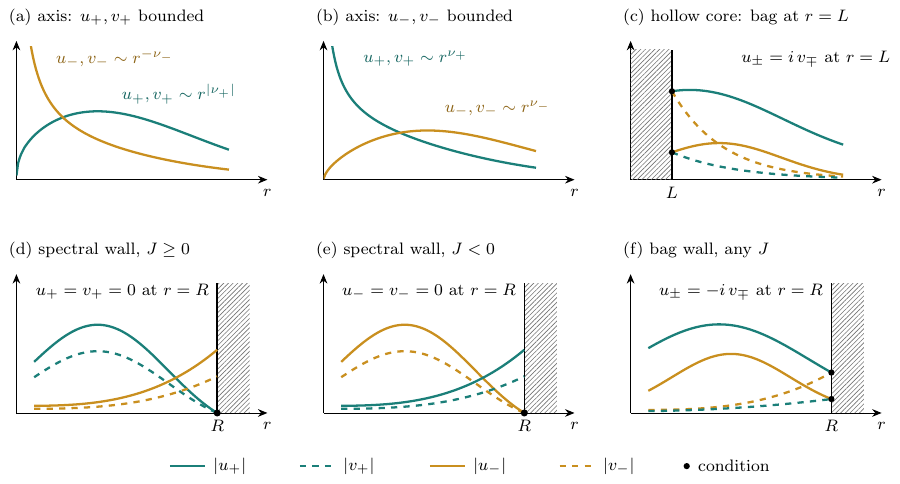}
\caption{Effect of the boundary conditions on the four radial components. Top: the two conditions at an ideal axis, for $-1<\nu_+<0$, and the bag condition at a hollow core. Bottom: the two forms of the spectral condition \eqref{eq:wall}, and the bag condition at the wall. In (c) and (f) $|u_+|=|v_-|$ and $|u_-|=|v_+|$ at the surface, with opposite phases because the outward normals are opposite.}
\label{fig:conditions}
\end{figure}

\corr{Fig.~\ref{fig:conditions} illustrates the conditions. The spectral condition sets one pair of components to zero, chosen by the sign of $J$. The bag condition has the same form for every $J$: no component vanishes, but each component of $u$ is tied to one of $v$.}

\begin{figure}[t]
\centering
\includegraphics[width=\textwidth]{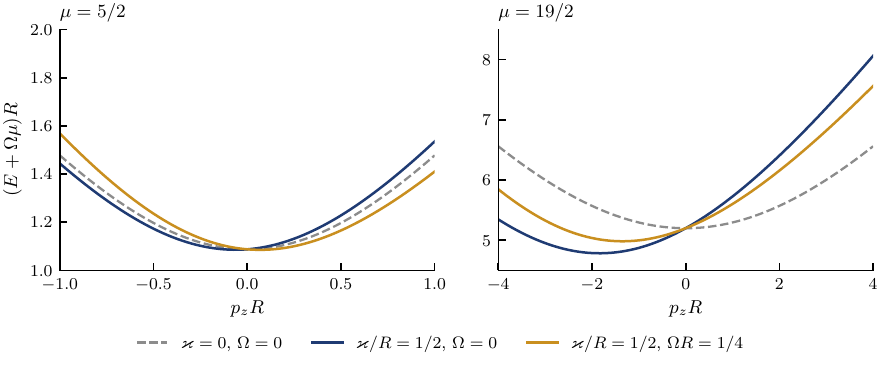}
\caption{Dispersion relation for the lowest radial level ($n_R=1$) at fixed $\mu$, for $\sigma^2=12$ ($R\simeq4.9\,\ell_B$) and $mR=1$; the (constant) rotational contribution to the energy, $-\Omega\mu$, has been removed. Since this level is localised at $r^2\simeq2\nu_+\ell_B^2$, the angular quantum number is a measure of the distance from the axis. Left: $\mu=5/2$ ($\nu_+=2$ at $p_z=0$, $r\simeq2\,\ell_B$), a state in the bulk. Right: $\mu=19/2$ ($\nu_+=9$, $r\simeq4.2\,\ell_B$), a state within one magnetic length from the wall. In the bulk the dislocation alone leaves the dispersion essentially unchanged, and rotation tilts it through the term $-\Omega\vk p_z$. Near the wall the dislocation alone already makes the dispersion asymmetric, since $p_z$ shifts $\nu_+=\ell_++\vk p_z$ and thus moves the state towards or away from the wall.}
\label{fig:dispersion}
\end{figure}

Fig.~\ref{fig:dispersion} shows the resulting dispersion relation at fixed $\mu$. Since $p_z$ enters the radial problem through $\nu_+=\ell_++\vk p_z$, a change of $p_z$ moves the state towards or away from the wall, so that near the wall the dispersion is asymmetric in $p_z$ even for $\Omega=0$. For near-axis channels, $\nu_+<0$, the asymmetry is already present in the unbounded problem, through the term $-2eB\vk p_z$ in $E^2$ (see Sec.~\ref{sec:unbounded}). The value $\vk/R=1/2$ used in the figure has been chosen only for presentation purposes: what really matters is that $\vk p_z$ is of order one, which for a Burgers vector small with respect to $\ell_B$ requires $|p_z|\gg1/\ell_B$.

{\color{corrcolor}
\subsection{MIT bag conditions at the wall}
\label{sec:bag}

The bag condition $-i\gamma^{\hat r}\psi=\psi$ mixes the two eigenspaces of $\hat S_3$, so that a mode is in general a superposition of the two polarisations. By \eqref{eq:firstorder} its four components depend on a single function $f(r)$, the solution $u_+$ selected at the axis, and on $g(r)=D_+f$. With $\mathcal{E}\equiv E+\Omega J$,
\begin{equation}
\tilde\psi=e^{-iEt}e^{ip_zz}e^{i\mu\varphi}\times
\begin{pmatrix}\left[p_z\,a+(\mathcal{E}+m)\,b\right]f(r)\\-i\,a\,g(r)\\\left[(\mathcal{E}-m)\,a+p_z\,b\right]f(r)\\-i\,b\,g(r)\end{pmatrix},
\qquad g=f'-\left(\frac{\nu_+}{r}-\frac{eBr}{2}\right)f,
\label{eq:bagspinor}
\end{equation}
where $a$ and $b$ are constants; the two modes \eqref{eq:spinor} correspond to $b/a=-p_z/[m(1-s_\pm)]$. The bag condition has a solution if $g^2+2m\,fg-\eps^2f^2=0$ at $r=R$, that is
\begin{equation}
\frac{g(R)}{f(R)}=-m\pm\sqrt{m^2+\eps^2}\,,\qquad\frac ba=-\frac{p_z}{\mathcal{E}\pm\sqrt{m^2+\eps^2}}\,.
\label{eq:bag}
\end{equation}

Each root is a single state for each sign of $\mathcal{E}$, because the bag condition and the Dirac operator at fixed $E$ and $p_z$ commute with
\begin{equation}
\hat\Sigma=\frac{\sigma^{12}\left(\mathcal{E}\gamma^0-p_z\gamma^3\right)}{\sqrt{\mathcal{E}^2-p_z^2}}\,,\qquad\hat\Sigma^2=1,
\label{eq:Sigma}
\end{equation}
the transverse polarisation in the frame where the longitudinal momentum vanishes. The two signs in \eqref{eq:bag} are its eigenvalues $\mp1$; for $p_z=0$, $\hat\Sigma$ reduces to $\hat S_3$ up to the sign of $\mathcal{E}$.

In terms of Kummer functions, \eqref{eq:bag} reads
\begin{equation}
\mathcal{G}(\xi^2)=-mR\pm\sqrt{m^2R^2+4\sigma^2\xi^2}\,,
\label{eq:bagkummer}
\end{equation}
where $\mathcal{G}=R\,g(R)/f(R)$ is, with the critical channel in brackets,
\begin{equation}
\mathcal{G}(\xi^2)=
\begin{cases}
-\dfrac{2\sigma^2\xi^2}{1+\nu_+}\,\dfrac{\Fone\left(1-\xi^2;2+\nu_+;\sigma^2\right)}{\Fone\left(-\xi^2;1+\nu_+;\sigma^2\right)}, & \nu_+\ge0\;\text{ (or $\nu_+>-1$, minus bounded)},\\[3ex]
2|\nu_+|\,\dfrac{\Fone\left(|\nu_+|-\xi^2;|\nu_+|;\sigma^2\right)}{\Fone\left(|\nu_+|-\xi^2;1+|\nu_+|;\sigma^2\right)}, & \nu_+\le-1\;\text{ (or $\nu_+<0$, plus bounded)}.
\end{cases}
\label{eq:bagG}
\end{equation}
The energies follow from \eqref{eq:energy}. In the first case $\eps=0$ also solves \eqref{eq:bagkummer}, with $u_-=v_-=0$, but the bag condition then requires $u_+=v_+=0$ at the wall, and therefore everywhere. This root must be discarded.

The function $\mathcal{G}$ decreases with $\eps^2$,
\begin{equation}
\frac{\partial}{\partial\eps^2}\frac{g(R)}{f(R)}=-\frac{1}{R\,f(R)^2}\int_0^Rdr\,r\,f(r)^2\,,
\label{eq:slope}
\end{equation}
and goes from $+\infty$ to $-\infty$ between two consecutive zeros of $u_+(R)$. For $m>0$ each of these intervals contains a root with the upper sign, then the zero of $u_-(R)$, then a root with the lower sign; in all the cases examined numerically there is exactly one root of each kind. Each pair of bag levels encloses the level given by $u_-(R)=0$, the spectral condition for $J<0$, and lies below the one given by $u_+(R)=0$, the spectral condition for $J\ge0$ (Fig.~\ref{fig:bag}(a)); for $mR\to\infty$ its two members tend to these two levels. In the first case of \eqref{eq:bagG} the lowest level is a single root, with the lower sign.

Fig.~\ref{fig:cases} shows the spectrum for the two conditions at the axis and the two at the wall. The two members of a pair are nearly degenerate away from the wall and separate close to it: for $\sigma^2=12$ and $mR=1$, the splitting of the level $n=1$ grows from $\Delta\xi^2=0.004$ at $\nu_+=0$ to $0.52$ at $\nu_+=6$. The member with the lower sign moves up monotonically, while the other goes below the Landau value, down to $\xi^2=0.909$ at $\nu_+=5$, and exceeds it only for $\nu_+>7$.

\begin{figure}[t]
\color{corrcolor}
\centering
\includegraphics[width=\textwidth]{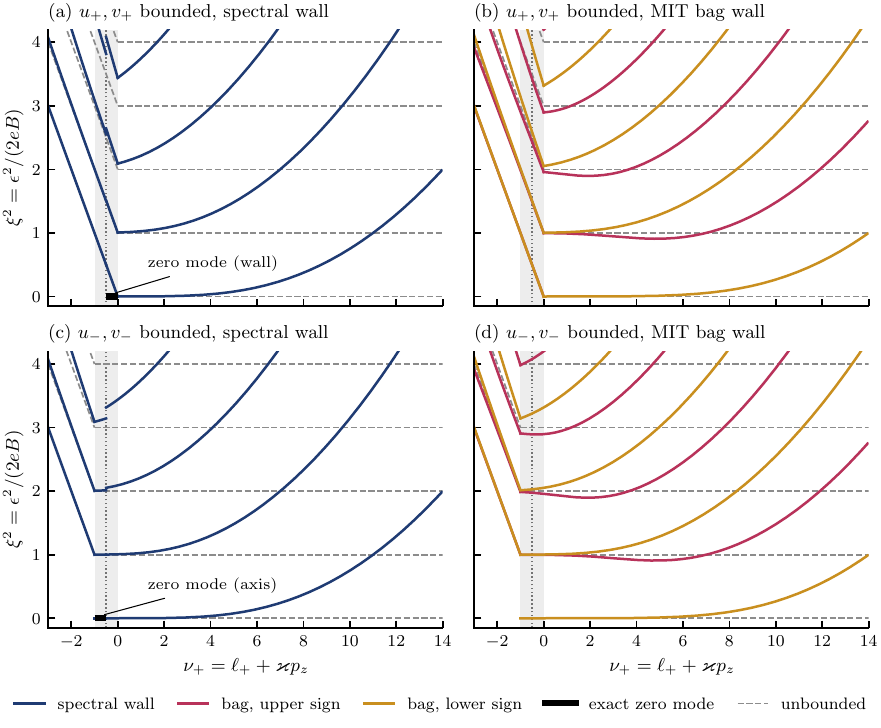}
\caption{Spectrum $\xi^2=\eps^2/(2eB)$ for the two conditions at the axis (rows) and at the wall (columns), with $\sigma^2=12$ and, for the bag, $mR=1$. Upper and lower sign refer to \eqref{eq:bagkummer}. Dashed lines: unbounded levels, \eqref{eq:unbounded} in (a) and (b), \eqref{eq:unboundedother} in (c) and (d). Grey band: critical channel. Dotted line: $J=0$; the jumps there in (a) and (c) occur because the spectral condition constrains a different component on each side. Thick black segments: exact zero modes.}
\label{fig:cases}
\end{figure}

The bag spectrum is continuous at $J=0$, but with an ideal axis the mismatch of one state found in Sec.~\ref{sec:unbounded} remains. The same happens with the spectral condition, since the zero mode at the wall exists only for $\nu_+<0$. The mismatch comes from the prescription at the axis and does not occur for a core of finite size (Sec.~\ref{sec:core}).

The condition corresponds to a large positive mass outside the cylinder (Fig.~\ref{fig:mass}); the opposite sign is equivalent to $m\to-m$. The radial equation for $f$ can be written as $g'+\left[(\nu_++1)/r-eBr/2\right]g=-\eps^2f$. Multiplying it by $r f$ and integrating, one finds
\begin{equation}
\eps^2\int_0^Rdr\,r\,f^2=\int_0^Rdr\,r\,g^2-R\,f(R)\,g(R)\,,
\label{eq:virial}
\end{equation}
where the axis does not contribute, since $r\,fg\to0$. If $-m^2\le\eps^2<0$ and $m>0$, both signs in \eqref{eq:bag} give $f(R)\,g(R)<0$, and the right-hand side is positive. Hence $\eps^2>0$ for all the states with $m>0$.

\begin{figure}[t]
\color{corrcolor}
\centering
\includegraphics{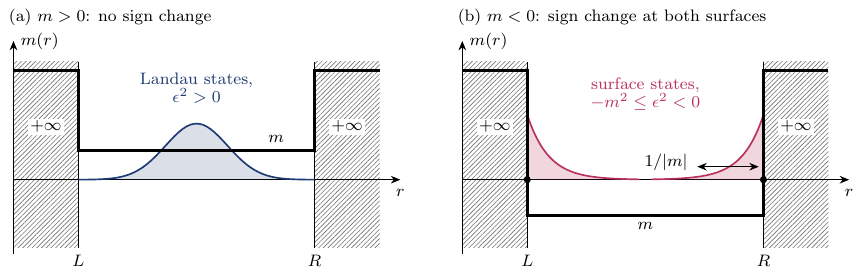}
\caption{The bag condition as the limit of a large positive mass outside (sketch). (a) For $m>0$ no state is bound to the surfaces. (b) For $m<0$ the mass changes sign at each surface (dots), which binds states that decay over a length $1/|m|$. The inner surface is present only for a hollow core (Sec.~\ref{sec:core}).}
\label{fig:mass}
\end{figure}

For $m<0$ the mass changes sign at the wall (Fig.~\ref{fig:mass}(b)), and the lowest level can have $-m^2\le\eps^2<0$. As $\nu_+$ grows, it reaches the lower bound $\eps^2=-m^2$ at a value $\nu_*$ (Fig.~\ref{fig:bag}(c)), close to which
\begin{equation}
\mathcal{E}^2\simeq p_z^2+\frac{c^2}{R^2}\left(\nu_+-\nu_*\right)^2,
\label{eq:surface}
\end{equation}
with $c$ of order one. This is the dispersion relation of a massless fermion on the surface, up to a gap of order $1/R$, since $\nu_+$ is discrete at fixed $p_z$. The state decays over a length of order $1/|m|$ from the wall, so that a genuine surface state requires $|m|R\gg1$.

\begin{figure}[t]
\color{corrcolor}
\centering
\includegraphics[width=\textwidth]{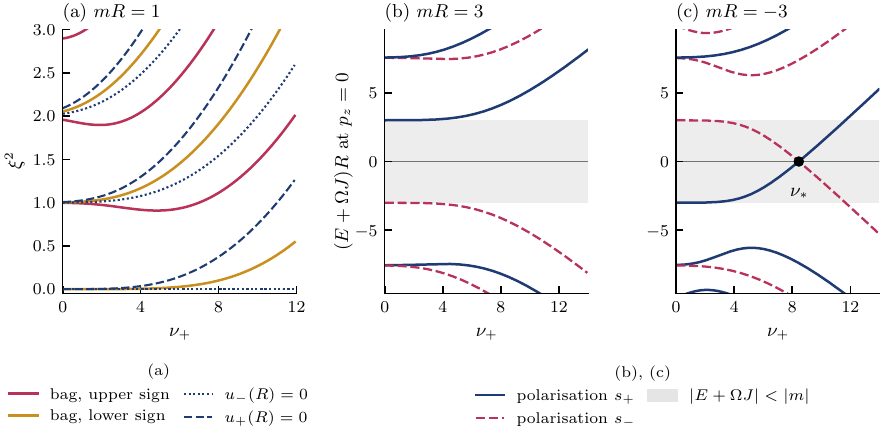}
\caption{Bag condition at the wall, for $\sigma^2=12$ and $\nu_+\ge0$, where the two conditions at the axis coincide. (a) Levels for $mR=1$, compared with the zeros of $u_-(R)$ and $u_+(R)$, i.e.\ the two forms of the spectral condition. (b), (c) Energies $E+\Omega J$ at $p_z=0$ for the two polarisations, with $mR=3$ and $mR=-3$. Grey band: $|E+\Omega J|<|m|$, i.e.\ $\eps^2<0$. No state enters it for $m>0$; for $m<0$ the lowest Landau level turns into a surface state, which crosses zero energy at $\nu_*\simeq8.45$.}
\label{fig:bag}
\end{figure}
}

{\color{corrcolor}
\subsection{A core of finite radius}
\label{sec:core}

The simplest core is a hollow cylinder of radius $L$, with the bag condition also at $r=L$. For $L<r<R$ both branches of \eqref{eq:gensol} are present, and the radial function of \eqref{eq:bagspinor} becomes, for noninteger $\nu_+$ (integer values are obtained as a limit),
\begin{align}
f(r)=e^{-eBr^2/4}\Bigg[&\alpha\,r^{-\nu_+}\,\Fone\left(-\frac{\eps^2}{2eB}-\nu_+;1-\nu_+;\frac{eBr^2}{2}\right)\nonumber\\
&+\beta\,r^{\nu_+}\,\Fone\left(-\frac{\eps^2}{2eB};1+\nu_+;\frac{eBr^2}{2}\right)\Bigg].
\label{eq:corefunction}
\end{align}
At $r=L$ the outward normal is $-\hat r$, so the bag condition is $+i\gamma^{\hat r}\psi=\psi$. It also commutes with \eqref{eq:Sigma}, so that a given sign in \eqref{eq:bag} corresponds to
\begin{equation}
\frac{g(L)}{f(L)}=m\mp\sqrt{m^2+\eps^2}\,,\qquad\frac{g(R)}{f(R)}=-m\pm\sqrt{m^2+\eps^2}\,.
\label{eq:corebag}
\end{equation}
These two conditions fix $\alpha/\beta$ and the energy; as before, $\eps=0$ with $g=0$ must be discarded. With the spectral condition at the wall, the second one is replaced by $f(R)=0$ for $J\ge0$ and $g(R)=0$ for $J<0$. In \eqref{eq:virial} the core adds $L\,f(L)\,g(L)$ to the right-hand side, which is positive for $m>0$ and $-m^2\le\eps^2<0$, so that all the states with $m>0$ still have $\eps^2>0$.

\begin{figure}[t]
\color{corrcolor}
\centering
\includegraphics[width=\textwidth]{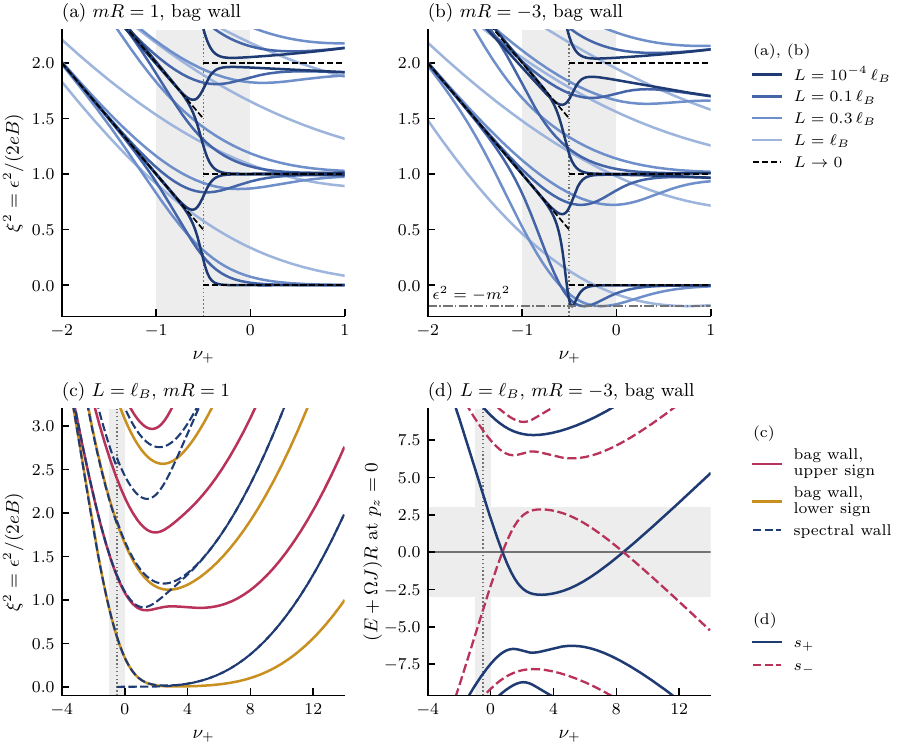}
\caption{Hollow core of radius $L$ with the bag condition at $r=L$, for $\sigma^2=12$. (a), (b) Levels near the critical channel (grey band) for several $L$. (c) Levels with the bag (solid) and spectral condition (dashed) at the wall. (d) Energies at $p_z=0$; the horizontal grey band is $|E+\Omega J|<|m|$.}
\label{fig:core}
\end{figure}

With the bag condition on both surfaces the spectrum is continuous in $\nu_+$ and no state is lost. For $L\to0$ (Fig.~\ref{fig:core}(a)) the levels tend to $\xi^2=n+|\nu_+|$ for $J<0$, as with bounded plus components, and $\xi^2=n$ for $J>0$, as with bounded minus components, as anticipated in Fig.~\ref{fig:counting}(c); the same limit is found with the spectral condition at the wall. The corrections vanish only as $(L/\ell_B)^{2|J|}$: at $\nu_+=-1/4$ and $mR=1$ the lowest level is at $\xi^2=0.082$, $0.022$ and $0.0020$ for $L/\ell_B=10^{-1}$, $10^{-2}$ and $10^{-4}$. At $J=0$ the corrections do not vanish, and for $L\to0$ the levels tend to values fixed by the condition at the core, different from those of both prescriptions: for $mR=1$ the lowest pair tends to $\xi^2\simeq0.23$ and $0.80$. For $L$ comparable to $\ell_B$ the levels are far from those of either prescription. For a real dislocation the core radius is of the order of the Burgers vector, so that the ideal axis is a good approximation only for $2\pi|\vk|\ll\ell_B$ and away from $J=0$.

For $L=\ell_B$ (Fig.~\ref{fig:core}(c)) the levels with $\nu_+<0$ are close to the core and almost independent of the condition at the wall, while for $\nu_+\gtrsim4$ the core has no visible effect. With the spectral condition at the wall, the core removes the degeneracy of the levels near the axis, while the jump at $J=0$ and the states at the wall with exponentially small $\eps$ remain.

For $m<0$ the core too binds surface states with $-m^2\le\eps^2<0$ (Figs.~\ref{fig:mass}(b) and~\ref{fig:core}(b)). Their branch reaches $\eps^2=-m^2$ at a value $\nu_c$ that tends to $-1/2$ for $L\to0$: for $mR=-3$, $\nu_c\simeq-0.47$, $-0.34$, $-0.16$ and $0.75$ for $L/\ell_B=10^{-4}$, $0.1$, $0.3$ and $1$. For each polarisation the lowest Landau level crosses zero energy twice, at the core and at the wall, with opposite slopes (Fig.~\ref{fig:core}(d)).
}

{\color{corrcolor}
\subsection{Number of states per Landau level and spectral flow}
\label{sec:counting}

We can replace the estimate \eqref{eq:bound} by a count on the confined spectrum. We take $\vk p_z$ integer, so that the condition at the axis plays no role. In the unbounded problem the level $n$ contains the channels $\nu_+=-n,-n+1,\dots$; in the cylinder we assign a channel to it as long as its energy lies below the midpoint $\eps^2/(2eB)=n+1/2$. If the midpoint is crossed at $\nu_+=\nu_c(n)$, the number of orbitals is $\mathcal{N}_n=\lfloor\nu_c(n)\rfloor+n+1$.

For $R\gg\ell_B$ the wall can be treated as flat, and $u_+$ at the wall is proportional to the parabolic cylinder function $D_{\xi^2}(-\sqrt2\,d)$, where $d\,\ell_B$ is the distance of the guiding centre from the wall. The spectral condition, $u_+(R)=0$, then gives
\begin{equation}
\mathcal{N}_n\simeq\sigma^2-d_n\,\frac{R}{\ell_B}\,,\qquad D_{n+1/2}\left(-\sqrt2\,d_n\right)=0\,,
\label{eq:count}
\end{equation}
up to terms that do not grow with $R$, where $-\sqrt2\,d_n$ is the lowest zero: $d_n=0.54$, $1.23$, $1.74$ and $2.15$ for $n=0$, $1$, $2$ and $3$. The loss is proportional to the perimeter and increases with $n$; $d_0$ explains the coefficient of $N_{1/2}$ in Sec.~\ref{sec:finiteR}. For the bag condition, \eqref{eq:bag} gives 
\begin{equation}
-\sqrt2\,h\,\frac{D_{h-1}(-\sqrt2\,d)}{D_h(-\sqrt2\,d)}=-m\ell_B\pm\sqrt{m^2\ell_B^2+2h}\,,\qquad h=n+\frac12\,.
\label{eq:countbag}
\end{equation}
The loss now depends on the mass: for the lowest level, $d_0=0.45$, $0.04$ and $-0.21$ for $m\ell_B=5$, $1/2$ and $0$. A heavy fermion behaves as with the spectral condition, while for a light one the lowest level loses almost no orbital, or even gains some.

The exact count agrees with \eqref{eq:count} to within two orbitals for $\sigma^2$ between $12$ and $160$ and $n\le2$: with the spectral condition and $\sigma^2=12$, the levels $n=0$, $1$ and $2$ keep $9$, $7$ and $5$ orbitals. In a small cylinder the degeneracy of the lowest level, relevant for instance to magnetic catalysis, is therefore not simply given by the magnetic flux, and depends on the boundary condition.

The transverse energies depend on $p_z$ only through $\nu_+=\ell_++\vk p_z$. When $p_z$ grows by $1/\vk$ they return to the same values, but each state has moved outwards by one orbit (Fig.~\ref{fig:flow}). Each Landau level gains one orbital at the axis and loses one at the wall, as in Laughlin's argument \cite{Laughlin:1981}, with the dislocation in the role of the flux tube. With an ideal axis the exchange is not continuous: a state is lost at $\nu_+=0$ if the plus components are bounded, and one appears at $\nu_+=-1$ if the minus components are bounded (Sec.~\ref{sec:unbounded}). With a hollow core it is continuous. In a similar way, a continuous family of boundary conditions is needed in~\cite{Kimura:2026} to define the spectral flow when the spectral projector jumps. Whether this flow corresponds to a transport of charge depends on the occupation of the states, which we do not discuss here.

\begin{figure}[t]
\color{corrcolor}
\centering
\includegraphics[width=\textwidth]{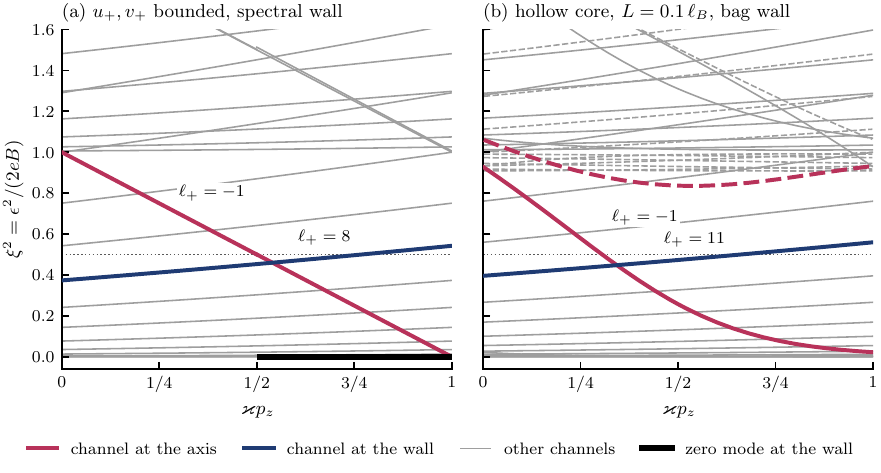}
\caption{Levels of all the channels $\ell_+$ as functions of $\vk p_z$ over one period, for $\sigma^2=12$; each curve continues in that of the next channel. In (b) $mR=1$, and solid and dashed lines are $s_+$ and $s_-$ for $E+\Omega J>0$, degenerate in (a) apart from the zero mode. Red: lowest states of the channel $\ell_+=-1$. Blue: the orbital of the lowest Landau level that crosses the midpoint $\xi^2=1/2$ (dotted line).}
\label{fig:flow}
\end{figure}
}

\subsection{Longitudinal momentum and possible discretisation along \texorpdfstring{$z$}{z}}
\label{sec:pz}

The previous results include rotation, a uniform magnetic field and a screw dislocation simultaneously. Even when $\Omega=0$, the dislocation parameter contributes to the radial eigenvalue problem through $\nu_\pm$ and therefore through $\xi^2_{\Upsilon_{n_R},\nu_\pm}$ in \eqref{eq:kummer}.

If, in addition, we impose a periodic identification along the $z$ direction,
\begin{equation}
\psi(\varphi,z)=\psi(\varphi,z+\Delta z)\,,
\label{eq:periodic}
\end{equation}
where $\Delta z$ represents the discrete translational spacing, then $p_z$ gets quantised. Using \eqref{eq:periodic} and the explicit mode functions gives
\begin{equation}
e^{ip_z\Delta z}=1.
\label{eq:pzquant}
\end{equation}
More in general, one may allow a quasi-periodic phase under the discrete translation. Writing
\begin{equation}
\cos\left(p_z\Delta z\right)=\cos\bar\theta,\qquad\sin\left(p_z\Delta z\right)=\sin\bar\theta,
\label{eq:quasi}
\end{equation}
one obtains $p_z\Delta z=\bar\theta+2\pi k$. For $\Delta z=2\pi\vk>0$ this gives
\begin{equation}
p_z=\frac{\bar\theta+2\pi k}{2\pi\vk},\qquad k\in\mathbb{Z},
\label{eq:pztheta}
\end{equation}
and hence $\nu_\pm=\ell_\pm+k+\bar\theta/2\pi$. As $\bar\theta$ grows by $2\pi$, every $\nu_\pm$ grows by one unit and the spectrum is mapped onto itself (again, as follows from Laughlin's suggestion \cite{Laughlin:1981}). For $\bar\theta=\pi$, $J=\mu+k+1/2$ is an integer and the channel $J=0$ is realised: with the assignment of $J=0$ made in \eqref{eq:wall}, it carries an exact zero mode. This mode, however, is exact only with bounded plus components at the axis: with a hollow core of any radius its energy becomes small but nonzero, $\xi^2\simeq4\times10^{-6}$ for $\sigma^2=12$ and $mR=1$, as for $0<J<1/2$. For periodic boundary conditions, $\bar\theta=0$, so that
\begin{equation}
p_z=\frac{2\pi k}{\Delta z},\text{with }k\in\mathbb{Z}.
\label{eq:pzper}
\end{equation}
For the specific identification $\Delta z=2\pi\vk$, this becomes $p_z=k/\vk$, so that $\nu_\pm=\ell_\pm+k\in\mathbb{Z}$. In this case the spectrum coincides with that of an undislocated system with the same period, up to the relabelling $\ell_\pm\to\ell_\pm+k$: together with the screw identification, $z\sim z+2\pi\vk$ gives back an ordinary cylinder. The dislocation is then felt only through a nonzero phase $\bar\theta$, which acts as an Aharonov--Bohm flux $\bar\theta/2\pi$ \cite{Kawamura:1978,Bausch:1998}. In the unbounded reference problem, the radial profiles then take the form \eqref{eq:laguerre}, with $|\nu_\pm|$ replaced by $|k+\ell_\pm|$. Using the same bulk localisation estimate as in the previous sections, the proposed range of $\ell_\pm$ follows from \eqref{eq:bound} with $\nu_\pm=\ell_\pm+k$. For the finite cylinder, the radial spectrum is obtained from \eqref{eq:kummer} with $\nu_\pm=\ell_\pm+k$, maintaining the wall prescription defined by $J=\mu+k$. A discrete $p_z$ spectrum also arises for a system of finite extent in the $z$ direction, although in that case its values are fixed by the boundary conditions at the longitudinal endpoints rather than by the screw identification itself; on top of that, for $\vk\ne0$, the problem no longer separates, since modes with momenta $p_z$ and $-p_z$ carry different shifted indices, $\ell_\pm+\vk p_z$ and $\ell_\pm-\vk p_z$.

\section{Discussion and conclusions}
\label{sec:conclusions}

The energy spectrum for fermions immersed in a magnetic field gets modified if further external conditions on the system are verified: this happens for example if the system is set to rotate or if its spatial geometry contains topological defects. In this paper, we have considered all these ingredients simultaneously, providing the description of the spectrum of a Dirac field in an axially symmetric rotating background with an ideal screw dislocation. While the magnetic field selects the Landau levels for the transverse motion and rotation introduces an energy shift that depends on the angular momentum, the dislocation couples longitudinal and angular dynamics. In general, the combined effect of these three mechanisms cannot be described simply by adding a rotational contribution in the Landau spectrum, because the helical structure influences the radial equations and from there enters the eigenvalues of the transverse problem. This means that an explicit dependence on the dislocation appears even if the rotation is switched off, despite the fact that local curvature vanishes outside the defect: geometric information enters directly the global mode structure, distinguishing the present setting from a modification driven by smooth curvature.

The ordinary Landau problem helps in understanding the difference: without the defect, in the unbounded, nonrotating limit, quantisation in the radial direction provides the standard relativistic levels and the corresponding degeneracies, but when the defect is switched on, the indices of the radial equations become fractional, and the near-axis levels move continuously between consecutive Landau levels as the longitudinal momentum varies. The comparison with the limit to the Landau setup requires also considering possible effects due to confinement. In the rotating system considered in this work, causality constrains the system to a cylindrical region with a finite radius, and the boundary conditions on the wall further contribute to determining the admissible energies: it should be understood that the unbounded Landau spectrum remains a reference only for modes that are sufficiently localised far away from the wall, while the spectrum of the confined system is determined from the zeros of the Kummer functions. These two descriptions can be compared in their common regime of validity, but they should not be imposed at the same time as independent quantisation conditions. The comparison with MIT bag conditions shows that the condition at the wall matters beyond the edge states: the bag mixes the two polarisations and, for a negative mass, binds at the wall states that behave as nearly massless fermions moving on the surface, through which the lowest Landau level crosses zero energy.

Apart from the conditions at the wall, in order to specify the spectral problem it is necessary to establish the behaviour of the field at the defect axis. Our local analysis finds a critical angular sector with two possible choices for the spinors, both with finite norm. Normalisability alone is not enough to pick up one of the two, and a further prescription turns out to be necessary, compatible with the relations among the components as driven by first-order Dirac equations; requiring the plus components to be bounded provides an analytical criterion to complete the definition of the modes, but the choice is ultimately fixed by the structure of the core. \corr{We have given the spectrum for both choices, bounded plus or bounded minus components, with spectral and MIT bag conditions at the wall, and for a hollow core: for small radius, this selects bounded plus components for negative total angular momentum and bounded minus components for positive values, while a core including the torsion could select a different behaviour.}

When comparing with the standard unbounded Landau problem, a further important caveat should be included regarding the definition of the bounds on the angular quantum numbers, which are usually derived from bulk localisation estimates. In the case of the lowest Landau level, the radial density profile has just one maximum: requiring this maximum to be inside the causal cylinder gives an estimate of the number of orbitals that can be regarded as bulk states. When considering higher Landau levels, however, the presence of radial nodes in the density profile produces several peaks, and the previous arguments become more ambiguous. Diagnostics based on the mean squared radius, rather than radial probability or density per unit area, could eventually add more information but would finally answer different localisation questions. None of these is equivalent to boundary conditions imposed at the wall: placing a maximum just inside the boundary does not ensure that the tail of an unbounded Landau profile is negligible at the cylindrical wall. It should be then clear that the use of these estimates partially restricts the application to the entire spectrum: when the magnetic field increases, the bulk approximation can improve for a fixed set of low radial modes, but those modes with increasing radial or angular quantum numbers could still be affected by the wall. States outside the estimated bulk interval are not forbidden in general, but they must be obtained from the confined problem. This comment becomes particularly appropriate for one-loop calculations that include both high-energy states and the low-energy states relevant to magnetic catalysis. \corr{With the spectral condition each level loses a number of orbitals proportional to the perimeter of the cylinder in units of the magnetic length, increasingly with the level, while with the bag condition the loss depends also on the mass, and a light fermion keeps almost all the orbitals of the lowest level.}

Back to the main problem, we have shown that longitudinal compactification changes a separate aspect of the spectrum: for an infinite defect axis, the longitudinal momentum is continuous, but periodic or quasi-periodic conditions discretise it; in the particular periodic case addressed in this work, the contribution to the angular indices becomes an integer and can be absorbed in a relabelling of the radial equations; this preserves also the total angular momentum that selects the condition at the wall, and hence the corresponding choice of components that must vanish. If, however, the longitudinal period is tied to the dislocation parameter, varying it modifies at the same time the helical geometry and the compactification length. The resulting variation of the spectrum contains then also an ordinary finite-size effect and the defect-free limit that retains a fixed, non-vanishing longitudinal quantum number does not recover a fixed momentum state on the noncompact axis. In order to interpret possible variations in the vacuum energy or in the thermodynamic potential as due to the defect, it is necessary to specify which physical lengths, boundary conditions and quantum-state specifications are kept fixed.

The spectrum and fermionic modes obtained in this work provide a starting point for a variety of further investigations. The next natural step would be determining how the effective action or the partition function should be constructed. In both cases, one should define a practical method to perform a mode sum while avoiding double counting of states. In a finite cylinder, the orbital states are enumerated explicitly and their multiplicity is already included in the mode sum, while the radial components linked by the first-order equations belong to the same spinor. The trace must therefore be organised in terms of admitted full spinors and independent polarisations, with the appropriate normalisation along the defect axis. Local observables also require the normalised mode profiles: a redistribution of the states close to the axis or to the wall could have relevant spatial effects even when the changes of spatially averaged quantities are small. A numerical comparison of the radial eigenvalues and local densities of states with those of a defect-free cylinder would surely help identify which changes originate near the axis, which occur near the wall, and which persist in the bulk, providing, on top of that, an independent direct test of the range in which the simpler Landau description is accurate.

The phenomena of magnetic catalysis and rotational magnetic inhibition motivate the application of the present study to the interacting fermionic case, the main question being how the spectral modifications induced by the screw dislocation affect the low-energy states involved in condensation. The simple shift of the single levels is not enough to suggest the enhancement or the suppression of a condensate. An initial calculation could then assume a spatially uniform condensate and utilise the spectrum of the finite cylinder, while a more refined treatment should take into account its radial dependence, distinguishing bulk effects from those due to the redistribution of the states near the boundaries. Understanding if a change induced by a defect is dominated by the former or the latter is a concrete question in the perspective of an effective action analysis.

As a final possible suggestion, it would certainly be interesting to look into transport during a slow cyclic variation of the longitudinal phase, and in particular questioning if the cycle can induce a net transfer of charge along the defect axis. The spectral flow shows what happens to the states during such a cycle: each Landau level gains one orbital at the axis and loses one at the wall, as in Laughlin's argument, and the exchange is continuous only for a core of finite size; whether this redistribution is accompanied by a transfer of charge along the axis remains the open question. In order to address this question, one should follow the fermionic states occupied during the cycle and calculate the induced current, distinguishing it from any equilibrium current. A simple relabelling of the momentum modes does not provide a solid proof for such transport; one should instead verify if the system realises an analogue ``Thouless pump'', namely a mechanism that transfers a quantised amount of charge through a slow and cyclic variation of the parameters, although the Hamiltonian returns to its initial form. While potentially fruitful, all these questions require a dedicated analysis, which we leave for future work.


\begin{thebibliography}{99}

\bibitem{Aharonov:1959} Y. Aharonov and D. Bohm, ``Significance of electromagnetic potentials in the quantum theory,'' Phys. Rev. \textbf{115} (1959), 485-491, doi:10.1103/PhysRev.115.485

\bibitem{Ehrenberg:1949} W. Ehrenberg and R. E. Siday, ``The refractive index in electron optics and the principles of dynamics,'' Proc. Phys. Soc. B \textbf{62} (1949) no.1, 8, doi:10.1088/0370-1301/62/1/303

\bibitem{DeWitt:1979} B. S. DeWitt, C. F. Hart and C. J. Isham, ``Topology and quantum field theory,'' Physica A \textbf{96} (1979) no.1-2, 197-211, doi:10.1016/0378-4371(79)90207-3

\bibitem{Helliwell:1986} T. M. Helliwell and D. A. Konkowski, ``Vacuum fluctuations outside cosmic strings,'' Phys. Rev. D \textbf{34} (1986), 1918-1920, doi:10.1103/PhysRevD.34.1918

\bibitem{Linet:1987} B. Linet, ``Quantum field theory in the space-time of a cosmic string,'' Phys. Rev. D \textbf{35} (1987), 536-539, doi:10.1103/PhysRevD.35.536

\bibitem{Casimir:1948} H. B. G. Casimir, ``On the attraction between two perfectly conducting plates,'' Indag. Math. \textbf{10} (1948) no.4, 261-263

\bibitem{Bordag:2009} M. Bordag, G. L. Klimchitskaya, U. Mohideen and V. M. Mostepanenko, \emph{Advances in the Casimir Effect} (Oxford University Press, Oxford, 2009).

\bibitem{Hiscock:1987} W. A. Hiscock, ``Semiclassical gravitational effects near cosmic strings,'' Phys. Lett. B \textbf{188} (1987), 317-320, doi:10.1016/0370-2693(87)91388-8

\bibitem{Flachi:2012} A. Flachi, ``Interacting fermions, boundaries, and finite size effects,'' Phys. Rev. D \textbf{86} (2012), 104047, doi:10.1103/PhysRevD.86.104047

\bibitem{Flachi:2013} A. Flachi, ``Strongly Interacting Fermions and Phases of the Casimir Effect,'' Phys. Rev. Lett. \textbf{110} (2013) no.6, 060401, doi:10.1103/PhysRevLett.110.060401

\bibitem{Volterra:1907} V. Volterra, ``Sur l'\'equilibre des corps \'elastiques multiplement connexes,'' Ann. Sci. \'Ec. Norm. Sup\'er. \textbf{24} (1907), 401

\bibitem{Bilby:1955} B. A. Bilby, R. Bullough and E. Smith, ``Continuous distributions of dislocations: a new application of the methods of non-Riemannian geometry,'' Proc. R. Soc. Lond. A \textbf{231} (1955), 263

\bibitem{Kleinert:1989} H. Kleinert, \emph{Gauge Fields in Condensed Matter, Vol. II: Stresses and Defects} (World Scientific, Singapore, 1989).

\bibitem{Katanaev:1992} M. O. Katanaev and I. V. Volovich, ``Theory of defects in solids and three-dimensional gravity,'' Annals Phys. \textbf{216} (1992), 1-28, doi:10.1016/0003-4916(52)90040-7

\bibitem{Katanaev:2005} M. O. Katanaev, ``Geometric theory of defects,'' Phys. Usp. \textbf{48} (2005), 675-701, doi:10.1070/PU2005v048n07ABEH002027

\bibitem{Castro:2018} E. V. Castro, A. Flachi, P. Ribeiro and V. Vitagliano, ``Symmetry Breaking and Lattice Kirigami,'' Phys. Rev. Lett. \textbf{121} (2018) no.22, 221601, doi:10.1103/PhysRevLett.121.221601

\bibitem{Flachi:2019} A. Flachi and V. Vitagliano, ``Symmetry breaking and lattice kirigami: Finite temperature effects,'' Phys. Rev. D \textbf{99} (2019) no.12, 125010, doi:10.1103/PhysRevD.99.125010

\bibitem{Galtsov:1993} D. V. Gal'tsov and P. S. Letelier, ``Spinning strings and cosmic dislocations,'' Phys. Rev. D \textbf{47} (1993), 4273-4276, doi:10.1103/PhysRevD.47.4273

\bibitem{Puntigam:1997} R. A. Puntigam and H. H. Soleng, ``Volterra distortions, spinning strings, and cosmic defects,'' Class. Quant. Grav. \textbf{14} (1997), 1129-1149, doi:10.1088/0264-9381/14/5/017

\bibitem{Kawamura:1978} K. Kawamura, ``A new theory on scattering of electrons due to spiral dislocations,'' Z. Phys. B \textbf{29} (1978), 101

\bibitem{Bausch:1998} R. Bausch, R. Schmitz and L. A. Turski, ``Single-particle quantum states in a crystal with topological defects,'' Phys. Rev. Lett. \textbf{80} (1998), 2257-2260, doi:10.1103/PhysRevLett.80.2257

\bibitem{deSousaGerbert:1989cmp} Ph. de Sousa Gerbert and R. Jackiw, ``Classical and quantum scattering on a spinning cone,'' Commun. Math. Phys. \textbf{124} (1989), 229, doi:10.1007/BF01219196

\bibitem{Landau:1930} L. Landau, ``Diamagnetismus der Metalle,'' Z. Phys. \textbf{64} (1930) no.9, 629-637, doi:10.1007/BF01397213

\bibitem{Furtado:1999} C. Furtado and F. Moraes, ``Landau levels in the presence of a screw dislocation,'' EPL \textbf{45} (1999), 279-282, doi:10.1209/epl/i1999-00159-8

\bibitem{Marques:2001} G. De A Marques, C. Furtado, V. B. Bezerra and F. Moraes, ``Landau levels in the presence of topological defects,'' J. Phys. A \textbf{34} (2001), 5945-5954, doi:10.1088/0305-4470/34/30/306

\bibitem{Carvalho:2011} J. Carvalho, C. Furtado and F. Moraes, ``Dirac oscillator interacting with a topological defect,'' Phys. Rev. A \textbf{84} (2011) no.3, 032109, doi:10.1103/PhysRevA.84.032109

\bibitem{Cunha:2016} M. S. Cunha, C. R. Muniz, H. R. Christiansen and V. B. Bezerra, ``Relativistic Landau levels in the rotating cosmic string spacetime,'' Eur. Phys. J. C \textbf{76} (2016) no.9, 512, doi:10.1140/epjc/s10052-016-4357-5

\bibitem{ZareEtAl2022}
S.~Zare, H.~Hassanabadi and G.~Junker,
``Influences of Lorentz symmetry violation on charged Dirac fermions in cosmic dislocation space-time,''
Gen. Rel. Grav. \textbf{54} (2022) no.7, 69,
doi:10.1007/s10714-022-02961-0

\bibitem{FurtadoEtAl2026}
C.~Furtado, O.~Mustafa, H.~Hassanabadi and A.~Guvendi,
``Magnetic localization and spectral asymmetry of a charged particle at a screw dislocation,''
[arXiv:2610.10555 [cond-mat.mes-hall]]

\bibitem{Gusynin:1994} V. P. Gusynin, V. A. Miransky and I. A. Shovkovy, ``Catalysis of dynamical flavor symmetry breaking by a magnetic field in 2+1 dimensions,'' Phys. Rev. Lett. \textbf{73} (1994), 3499-3502 [erratum: Phys. Rev. Lett. \textbf{76} (1996), 1005], doi:10.1103/PhysRevLett.73.3499

\bibitem{Gusynin:1996} V. P. Gusynin, V. A. Miransky and I. A. Shovkovy, ``Dimensional reduction and catalysis of dynamical symmetry breaking by a magnetic field,'' Nucl. Phys. B \textbf{462} (1996), 249-290, doi:10.1016/0550-3213(96)00021-1

\bibitem{Miransky:2015} V. A. Miransky and I. A. Shovkovy, ``Quantum field theory in a magnetic field: From quantum chromodynamics to graphene and Dirac semimetals,'' Phys. Rept. \textbf{576} (2015), 1-209, doi:10.1016/j.physrep.2015.02.003

\bibitem{Flachi:2015} A. Flachi, K. Fukushima and V. Vitagliano, ``Geometrically induced magnetic catalysis and critical dimensions,'' Phys. Rev. Lett. \textbf{114} (2015) no.18, 181601, doi:10.1103/PhysRevLett.114.181601

\bibitem{Vilenkin:1980} A. Vilenkin, ``Quantum field theory at finite temperature in a rotating system,'' Phys. Rev. D \textbf{21} (1980), 2260-2269, doi:10.1103/PhysRevD.21.2260

\bibitem{Chen:2016} H. L. Chen, K. Fukushima, X. G. Huang and K. Mameda, ``Analogy between rotation and density for Dirac fermions in a magnetic field,'' Phys. Rev. D \textbf{93} (2016) no.10, 104052, doi:10.1103/PhysRevD.93.104052

\bibitem{Fukushima:2019} K. Fukushima, ``Extreme matter in electromagnetic fields and rotation,'' Prog. Part. Nucl. Phys. \textbf{107} (2019), 167-199, doi:10.1016/j.ppnp.2019.04.001

\bibitem{Jiang:2016} Y. Jiang and J. Liao, ``Pairing phase transitions of matter under rotation,'' Phys. Rev. Lett. \textbf{117} (2016) no.19, 192302, doi:10.1103/PhysRevLett.117.192302

\bibitem{Chernodub:2017jhep} M. N. Chernodub and S. Gongyo, ``Interacting fermions in rotation: chiral symmetry restoration, moment of inertia and thermodynamics,'' JHEP \textbf{01} (2017), 136, doi:10.1007/JHEP01(2017)136

\bibitem{Hattori:2016} K. Hattori and Y. Yin, ``Charge redistribution from anomalous magnetovorticity coupling,'' Phys. Rev. Lett. \textbf{117} (2016) no.15, 152002, doi:10.1103/PhysRevLett.117.152002

\bibitem{Duffy:2003} G. Duffy and A. C. Ottewill, ``The rotating quantum thermal distribution,'' Phys. Rev. D \textbf{67} (2003), 044002, doi:10.1103/PhysRevD.67.044002

\bibitem{Ambrus:2014} V. E. Ambru\c{s} and E. Winstanley, ``Rotating quantum states,'' Phys. Lett. B \textbf{734} (2014), 296-301, doi:10.1016/j.physletb.2014.05.031

\bibitem{Ambrus:2016} V. E. Ambru\c{s} and E. Winstanley, ``Rotating fermions inside a cylindrical boundary,'' Phys. Rev. D \textbf{93} (2016) no.10, 104014, doi:10.1103/PhysRevD.93.104014

\bibitem{Ebihara:2017} S. Ebihara, K. Fukushima and K. Mameda, ``Boundary effects and gapped dispersion in rotating fermionic matter,'' Phys. Lett. B \textbf{764} (2017), 94-99, doi:10.1016/j.physletb.2016.11.010

\bibitem{Chernodub:2017prd} M. N. Chernodub and S. Gongyo, ``Effects of rotation and boundaries on chiral symmetry breaking of relativistic fermions,'' Phys. Rev. D \textbf{95} (2017) no.9, 096006, doi:10.1103/PhysRevD.95.096006

\bibitem{Liu:2018} Y. Liu and I. Zahed, ``Rotating Dirac fermions in a magnetic field in 1+2 and 1+3 dimensions,'' Phys. Rev. D \textbf{98} (2018) no.1, 014017, doi:10.1103/PhysRevD.98.014017

\bibitem{Chen:2017} H. L. Chen, K. Fukushima, X. G. Huang and K. Mameda, ``Surface Magnetic Catalysis,'' Phys. Rev. D \textbf{96} (2017) no.5, 054032, doi:10.1103/PhysRevD.96.054032

\bibitem{Tod:1994} K. P. Tod, ``Conical singularities and torsion,'' Class. Quant. Grav. \textbf{11} (1994), 1331, doi:10.1088/0264-9381/11/5/019

\bibitem{Birrell:1982} N. D. Birrell and P. C. W. Davies, \emph{Quantum Fields in Curved Space} (Cambridge University Press, Cambridge, 1982).

\bibitem{Parker:2009} L. Parker and D. Toms, \emph{Quantum Field Theory in Curved Spacetime: Quantized Fields and Gravity} (Cambridge University Press, Cambridge, 2009).

\bibitem{Schluter:1983} P. Schluter, K. h. Wietschorke and W. Greiner, ``The Dirac Equation On Orthogonal Coordinate Systems: I. The Local Representation,'' J. Phys. A \textbf{16} (1983), 1999-2016, doi:10.1088/0305-4470/16/9/024

\bibitem{Sokolov:1986} A. A. Sokolov and I. M. Ternov, \emph{Radiation from Relativistic Electrons} (American Institute of Physics, New York, 1986).

\bibitem{Bagrov:1990} V. G. Bagrov and D. M. Gitman, \emph{Exact Solutions of Relativistic Wave Equations} (Kluwer, Dordrecht, 1990).

\bibitem{Bateman:1953} H. Bateman, \emph{Higher Transcendental Functions}, Vol. I, edited by A. Erd\'elyi, W. Magnus, F. Oberhettinger, and F. G. Tricomi, McGraw-Hill, New York, 1953.

\bibitem{deSousaGerbert:1989prd} Ph. de Sousa Gerbert, ``Fermions in an Aharonov-Bohm field and cosmic strings,'' Phys. Rev. D \textbf{40} (1989), 1346, doi:10.1103/PhysRevD.40.1346

\bibitem{Alford:1989} M. G. Alford, J. March-Russell and F. Wilczek, ``Enhanced baryon number violation due to cosmic strings,'' Nucl. Phys. B \textbf{328} (1989), 140-158, doi:10.1016/0550-3213(89)90096-5

\bibitem{Hagen:1990} C. R. Hagen, ``Aharonov-Bohm scattering of particles with spin,'' Phys. Rev. Lett. \textbf{64} (1990), 503, doi:10.1103/PhysRevLett.64.503

\bibitem{Kay:1991} B. S. Kay and U. M. Studer, ``Boundary conditions for quantum mechanics on cones and fields around cosmic strings,'' Commun. Math. Phys. \textbf{139} (1991), 103-140, doi:10.1007/BF02102731

\bibitem{Ran:2009} Y. Ran, Y. Zhang and A. Vishwanath, ``One-dimensional topologically protected modes in topological insulators with lattice dislocations,'' Nature Phys. \textbf{5} (2009), 298-303, doi:10.1038/nphys1220

\bibitem{Sumiyoshi:2016} H. Sumiyoshi and S. Fujimoto, ``Torsional chiral magnetic effect in a Weyl semimetal with a topological defect,'' Phys. Rev. Lett. \textbf{116} (2016) no.16, 166601, doi:10.1103/PhysRevLett.116.166601

\bibitem{Chernodub:2017prb} M. N. Chernodub and M. A. Zubkov, ``Chiral anomaly in Dirac semimetals due to dislocations,'' Phys. Rev. B \textbf{95} (2017) no.11, 115410, doi:10.1103/PhysRevB.95.115410

\bibitem{Hehl:1976} F. W. Hehl, P. von der Heyde, G. D. Kerlick and J. M. Nester, ``General relativity with spin and torsion: Foundations and prospects,'' Rev. Mod. Phys. \textbf{48} (1976), 393-416, doi:10.1103/RevModPhys.48.393

\bibitem{Shapiro:2002} I. L. Shapiro, ``Physical aspects of the space-time torsion,'' Phys. Rept. \textbf{357} (2002), 113, doi:10.1016/S0370-1573(01)00030-8

\bibitem{Rabi:1928} I. I. Rabi, ``Das freie Elektron im homogenen Magnetfeld nach der Diracschen Theorie,'' Z. Phys. \textbf{49} (1928), 507

\bibitem{Johnson:1949} M. H. Johnson and B. A. Lippmann, ``Motion in a constant magnetic field,'' Phys. Rev. \textbf{76} (1949) no.6, 828, doi:10.1103/PhysRev.76.828

\bibitem{Aharonov:1979} Y. Aharonov and A. Casher, ``Ground state of a spin-1/2 charged particle in a two-dimensional magnetic field,'' Phys. Rev. A \textbf{19} (1979), 2461-2462, doi:10.1103/PhysRevA.19.2461

\bibitem{Halperin:1982} B. I. Halperin, ``Quantized Hall conductance, current-carrying edge states, and the existence of extended states in a two-dimensional disordered potential,'' Phys. Rev. B \textbf{25} (1982), 2185-2190, doi:10.1103/PhysRevB.25.2185

\bibitem{ChenHuangMameda2024}
H.~L.~Chen, X.~G.~Huang and K.~Mameda,
``Do charged-pions condense in a magnetic field with rotation?,''
JHEP \textbf{02} (2024), 216,
doi:10.1007/JHEP02(2024)216

\bibitem{Chodos:1974} A. Chodos, R. L. Jaffe, K. Johnson, C. B. Thorn and V. F. Weisskopf, ``New extended model of hadrons,'' Phys. Rev. D \textbf{9} (1974), 3471, doi:10.1103/PhysRevD.9.3471

\bibitem{Kimura:2026} T. Kimura and S. Sharma, ``Dirac operators, APS boundary conditions, and spectral flow on a finite warped cylinder,'' [arXiv:2603.23275 [math-ph]].

\bibitem{Laughlin:1981} R. B. Laughlin, ``Quantized Hall conductivity in two dimensions,'' Phys. Rev. B \textbf{23} (1981), 5632-5633, doi:10.1103/PhysRevB.23.5632

\end{thebibliography}
\end{document}